# From Substitution to Augmentation: How Generative AI Changes Temporal Coordination in Distributed Teams

**Bruce (Siyuan) Jin**
The Hong Kong University of Science and Technology, siyuan.jin@connect.ust.hk

**Lynn Wu**
The Wharton School, University of Pennsylvania, wulynn@wharton.upenn.edu

**Wei Thoo Yue**
City University of Hong Kong, Wei.T.Yue@cityu.edu.hk

**Kar Yan Tam**
The Hong Kong University of Science and Technology, kytam@ust.hk

**Eros Ye**
Industry

December 2026

## Abstract

Generative AI can answer developers’ questions while senior colleagues are offline, potentially improving productivity for both teams and individuals. Using company records covering 7,074 teams at a global technology firm from January 2024 through May 2025, we study whether an AI coding assistant is especially valuable to teams whose members work across time zones. In such teams, junior developers may otherwise wait for senior expertise. At the team level, adoption increases software releases by 7% and code submissions and review requests by 92%. These gains grow with the time-zone gap among team members, particularly between junior and senior members, but are unrelated to physical distance or gaps among junior members. At the individual level, in months when junior developers use AI, those with wider time-zone gaps to senior colleagues shift from review requests toward code submissions. Senior developers also make more submissions, including those who never use the assistant. Together, these findings suggest that AI improves team productivity by reducing delays in junior developers’ access to expertise while also improving individual productivity by enabling juniors to work more independently and allowing seniors to focus on their own work. More broadly, when organizational expertise is documented and accessible to AI, firms may coordinate more effectively across wider time-zone gaps and gain greater flexibility in where they locate junior talent relative to senior colleagues. The larger gains in teams with wider time-zone gaps suggest that AI and distributed staffing may complement each other.

*Use of AI tools.* The authors used Claude (Anthropic) to revise and reorganize text, to write and check analysis and figure code, and to check numbers and references. The authors reviewed and edited the output and take full responsibility for the content.

# 1. Introduction

*"…my hope is some day, when the next Aristotle is alive, we can capture the underlying world view of that Aristotle in a computer, and some day, some student will be able to not only read the words Aristotle wrote but ask Aristotle a question, and get an answer."*

Steve Jobs, 1985

Firms spread software teams across time zones so they can hire talent wherever it is. At Microsoft, about a third of meetings include employees in different time zones (Mok et al., 2023). But the expertise a team runs on often sits with a few senior members, and junior developers access it by asking them, which works only when both are online. Consider a junior developer changing an unfamiliar software component who needs to know why a function handles an error as it does. If the senior colleague who knows has left for the day, the developer sends a message and waits. The wait grows with the time-zone gap, the difference between two members’ local clock times, because wider gaps leave fewer shared working hours (O’Leary & Cummings, 2007) and slow information exchange (Cummings et al., 2009). At a Fortune 100 company, a one-hour wider gap reduces employees’ real-time communication by 11% (Chauvin et al., 2024). We call aligning work across such gaps temporal coordination.

This cost falls unevenly. In the firm we study, 48% of team memberships in the United States and the United Kingdom are senior, compared with 22% in India and China. A senior developer on the U.S. West Coast and a junior developer in India share no hours of a nine-to-five workday, so each question and follow-up can take a full day to answer. Firms therefore trade talent and labor costs against overlap in working hours: placing junior developers where talent is available may put them beyond the reach of the senior colleagues who hold needed answers. Shared hours matter because developers depend on one another to move work forward. A junior developer may need a senior colleague’s answer to finish a change, and the team still has to review, test, and integrate it before release.

An AI coding assistant could remove one of those delays by answering the junior developer’s question while the senior colleague is offline. The developer might finish the change sooner, yet the team may ship no more software if review, testing, or integration remains the bottleneck. Faster coding can even increase the workload of the colleagues responsible for those steps. Song et al. (2026) find that Copilot increases code contributions while lengthening integration time. Field experiments show that AI can help individual developers complete more tasks (Cui et al., 2026), but not necessarily at the organization level, and recent evidence finds substantially larger gains in code production than in releases (Demirer et al., 2026). We know less about when established software teams can turn these individual gains into more shipped software.

One way AI could increase team output is by reducing demands on senior developers as well as delays for junior developers. We study the introduction of an AI coding assistant at a global technology firm from January 2024 through May 2025. Company records cover 75,912 developers in 7,074 teams. Teams adopt the assistant in different months. We compare changes within adopting teams with changes in teams that have not yet adopted or never adopt during the study period. Our primary outcome is software releases, which mostly reach customers after review and tests. We also examine code submissions and review requests, which capture activity earlier in the development process. A team counts as an adopter from the first month any member uses the assistant. We find that adoption raises releases by 7% and contributions, the sum of code submissions and review requests, by 92%.

We next examine whether the gains vary with a team’s time-zone gap, distinct from physical distance. Stockholm and Cape Town are about 6,400 miles apart but share roughly seven hours of a nine-to-five workday, whereas San Francisco and Hong Kong are about 6,900 miles apart and share none. If delayed access to expertise limits output, adoption gains may be larger when team members have wider time-zone gaps, even at a given physical distance. We find that adoption gains rise with the team’s average time-zone gap and show null effects for physical distance. Compared with a team in the same time zone, adoption yields about 10% more releases and 20% more contributions in a team whose members are one hour apart on average, consistent with AI reducing delays in accessing answers.

If timely access to expertise matters, the gap between junior and senior members may be more informative than the average gap among all team members (Garicano, 2000). We define senior members as those at the team’s highest recorded job level. Senior members have about twice the firm tenure of junior members on average. We find that adoption gains rise with the senior-junior gap and show null effects for gaps among junior members, as expected if AI eases access to senior members’ expertise.

Within teams, junior members’ AI use can affect their own work directly and senior members’ work indirectly (Hudgens & Halloran, 2008). We find that, in months when junior members use AI, those with wider gaps to senior members show a larger increase in submissions and a smaller increase in review requests than colleagues with narrower gaps. In the same months, senior members make 11.9% more submissions. Even those who never use the assistant make 3.5% more. The submission gain also rises with senior members’ time-zone gaps to junior colleagues. The increase in senior members’ submissions is consistent with a spillover from junior members’ AI use.

Prior studies find larger gains for less experienced workers in customer support and software development, consistent with AI supplying knowledge these workers lack (Brynjolfsson et al., 2025; Cui et al., 2026). Our findings extend this work by showing how the gains vary with junior developers’ access to senior colleagues and may extend to teammates who never use the assistant. One possible explanation is that AI answers some questions juniors would otherwise ask seniors. Answering colleagues takes time away from experienced workers’ own tasks (Emanuel et al., 2026).

The returns to AI can thus depend on staffing choices firms have already made. In our setting, teams with wider time-zone gaps between junior and senior developers see larger gains in software releases after adoption. This pattern points to a potential complement between AI and distributed staffing. Staffing across time zones gives firms access to a wider talent pool. An AI assistant that draws on documented expertise may reduce one of the coordination costs of doing so: waiting for senior colleagues to come online. Firms with distributed teams may therefore realize greater gains from AI.

# 2. Related Literature

## 2.1. Generative AI and Worker Productivity

Generative AI raises individual productivity. Studies that compare workers with and without AI access find gains in professional writing (Noy & Zhang, 2023), consulting (Dell’Acqua et al., 2026), customer support (Brynjolfsson et al., 2025), and software development (Cui et al., 2026). However, AI use reduces correctness on tasks beyond its capabilities (Dell’Acqua et al., 2026), and gains in writing code carry through only partly to actual software releases (Demirer et al., 2026). These findings are consistent with accounts in which technology both displaces and creates tasks (Autor, 2015; Acemoglu & Restrepo, 2019). Less experienced workers benefit more in customer support and software development, and both studies present evidence that AI supplies knowledge these workers lack (Brynjolfsson et al., 2025; Cui et al., 2026). These studies suggest that AI raises worker productivity most on tasks within its capabilities and for workers who lack the knowledge it holds.

Within firms, workers solve problems they can handle themselves and refer harder problems to experts. Easier access to knowledge lets workers solve more problems independently and enables each expert to support more people (Bloom et al., 2014; Garicano, 2000). But answering colleagues’ questions takes time away from experts’ own work. For example, when software engineers sit near their teammates, less experienced engineers receive more feedback on their code, while experienced engineers write less code (Emanuel et al., 2026). Conversely, when a software team sets aside time free from interruptions, its productivity rises (Perlow, 1999). Generative AI may protect experts’ time by answering some questions that workers would otherwise direct to them. In customer support, AI assistance reduces customers’ requests for manager intervention (Brynjolfsson et al., 2025). In programming, questions on Stack Overflow fell after ChatGPT’s release, especially for well-documented topics and among less experienced users (Xue et al., 2026). This evidence suggests that AI can help workers solve more problems independently and free experts to focus on their own tasks.

In established software teams, the effects of AI can extend to coworkers who never use it. Junior developers often rely on senior colleagues for project-specific answers. If an assistant resolves some of those questions, senior developers may have more time for their own work. A comparison of developers with and without AI access can overlook these spillovers when both groups work on the same teams (Hudgens & Halloran, 2008). We examine whether junior members’ AI use is associated with changes in senior members’ code submissions, including among seniors who never use the assistant.

## 2.2. Access to Expertise in Distributed Teams

Distributed-team research distinguishes physical separation, which limits face-to-face meetings, from time-zone separation, which limits shared working hours. Cross-site software development slows communication (Herbsleb & Mockus, 2003). Working across time zones adds delays beyond those of working across sites (Cummings et al., 2009) and is linked to coordination and technical-team performance (Espinosa et al., 2012).

Earlier technologies ease physical separation more than time-zone separation. Communication technologies lower the cost of asking a colleague, and knowledge-management technologies lower the cost of acquiring knowledge without asking (Bloom et al., 2014; Garicano, 2000). As Table 1 shows, earlier tools help developers exchange messages or consult written resources across time zones, but developers may still have to wait for a colleague when the answer is undocumented. Telephone calls allow detailed discussion but require both colleagues at once (Olson & Olson, 2000). Email and chat deliver a question at any hour, but the answer still waits for the recipient. Shared repositories and search engines make documents and code available at any hour but leave the developer to find and interpret them, especially when missing context hampers dispersed collaboration (Cramton, 2001). Knowledge can remain hard to transfer even when it is available (Szulanski, 1996), and how easily it moves depends on how it is expressed (Zander & Kogut, 1995).

Generative AI combines both technologies. The developer asks, as with a colleague, and the assistant answers at any hour using the team’s code, tests, documentation, and firm policies. Of these technologies, only generative AI can provide a contextual answer without shared working hours or an expert’s immediate reply. By reducing dependence on synchronous access for questions covered by these sources, AI may help firms coordinate teams across wider time-zone gaps. It cannot replace colleagues for undocumented knowledge, complex decisions, or review.

**Table 1. Generative AI and Earlier Technologies for Access to Expertise**

| Technology | Contextual answer | Needs shared hours | Needs expert reply | Studied in asynchronous teams |
| --- | --- | --- | --- | --- |
| Communication technology: the developer asks, and a colleague answers | | | | |
| Video, phone | Yes | Yes | Yes | Chauvin et al. (2024) |
| Email, chat | Yes | No | Yes | Cummings et al. (2009) |
| Knowledge-management technology: the developer searches stored documents | | | | |
| Wikis, repositories | No | No | No | No |
| Search engines | No | No | No | No |
| Generative AI does both: the developer asks, and the answer comes from the team’s code, tests, and documentation and from firm policies | | | | |
| Generative AI | Yes | No | No | This paper |

Notes. This table examines how generative AI differs from earlier technologies in providing expertise. The first two groups follow the cost of asking and the cost of acquiring knowledge in Garicano (2000) and Bloom et al. (2014). An answer is contextual when it applies knowledge to the worker’s specific question. Stored documents leave the worker to locate and interpret the material for the task. The last column cites the related studies.

## 3. Theoretical Framework

### 3.1. Time-Zone Gaps and Team-Level Gains from AI

Individual productivity gains do not necessarily translate into higher team output. In software development, work is interdependent. Developers may need colleagues’ expertise to complete a task, while answering their questions takes time from those colleagues’ own work. Whether AI improves team output may therefore depend on how it changes access to expertise across team members.

Our argument starts from the knowledge hierarchy in Section 2.1 (Garicano, 2000). Workers solve problems they know how to handle and ask more knowledgeable colleagues for help with the rest. Whether workers seek help depends on the cost of asking a colleague and the cost of finding the knowledge themselves, as discussed in Section 2.2. Each unanswered question can delay a task. For example, a developer may know how to make a change but need a colleague to explain a project-specific rule before finishing it. Until the developer gets an answer, the release may be delayed.

Time-zone gaps can delay access to a colleague’s expertise. When a question arrives after that colleague’s workday, the developer may wait until the next day for an answer. Follow-up questions can extend the delay (Cummings et al., 2009). Wider gaps also mean fewer shared working hours, even when the difference is only one hour. Physical distance, by contrast, does not add to the delay when the time-zone gap is held constant: colleagues can exchange messages whenever their working hours overlap. The resulting delay makes the cost of asking for expertise depend on when that knowledge is needed as well as on who holds it. An AI assistant may ease this constraint by making some answers available at any hour.

An AI coding assistant may help developers move forward without waiting for a colleague. It can interpret a problem, reason through possible solutions, and generate code or an explanation using general programming knowledge and the team’s code, tests, and documentation. How much it helps depends on whether its capabilities and available information are sufficient for the task, and whether the developer can judge its answer (Baird & Maruping, 2021). Some questions still require colleagues because the answer depends on tacit knowledge, such as why the team made an undocumented design choice or how it weighs competing priorities. Colleagues also provide accountability and shared understanding (Okhuysen & Bechky, 2009), and remain responsible for decisions and for reviewing work before release. Because wider time-zone gaps make colleagues’ expertise harder to access, AI adoption may yield larger gains in teams with wider gaps. If true, this would suggest that AI may make it more feasible for firms to assemble teams across a broader range of locations, although our analysis tests output in existing teams rather than hiring or relocation. We therefore hypothesize:

**H1.** *Adoption of an AI coding assistant raises contributions and releases more in teams with wider time-zone gaps, conditional on physical distance.*

## 3.2. Junior Members’ AI Use and Their Own Output

We first consider how junior members’ AI use may affect their own work. Junior developers are more likely than senior colleagues to encounter questions they cannot answer on their own because they have less experience with the team’s code and conventions. Senior members are more likely to know the answers because they have spent more time working with the team’s code, tests, and policies. They may also know the reasoning behind design decisions that were never documented. This difference reflects Garicano’s (2000) knowledge hierarchy, in which more knowledgeable workers handle problems that others cannot solve. An AI assistant may answer some questions in place of senior colleagues, helping juniors keep working.

This shift toward independent work should be greater when juniors and seniors work farther apart in time. Juniors who share working hours with a senior can often get a quick answer. Those who do not may wait until the next day. While they wait, a task can stall, and switching to other work may not fully dispel their attention to the unresolved question, which can hurt performance on the next task (Leroy, 2009). Juniors may also be less likely to seek help from colleagues who are harder to reach (Borgatti & Cross, 2003). By answering some questions immediately, the assistant may therefore make the greatest difference to juniors with the least overlap with senior colleagues.

**H2.** *Junior members’ AI use is associated with a larger shift toward independent work when their time-zone gaps to senior members are wider.*

### 3.3. Spillovers to Senior Members’ Output

Junior members’ AI use may also affect senior members’ output, even when those seniors do not use the assistant. When an AI assistant answers a junior member’s question, it may save a senior colleague from answering it. For example, a senior developer who usually spends the first hour of the day responding to questions raised overnight may instead begin work on design decisions or complex reviews. By reducing the questions seniors would otherwise answer, juniors’ AI use may free senior members to do more of their own work, including seniors who never use the assistant.

This indirect gain should be larger when senior members have wider time-zone gaps from their junior colleagues. Wider gaps reduce opportunities for synchronous communication (Chauvin et al., 2024), making it harder to establish shared understanding and resolve misunderstandings. Written exchanges require more effort to provide background and may involve additional messages to clarify the answer (Clark & Brennan, 1991). Although video calls and other synchronous media can support shared understanding better than email (Dennis et al., 2008), they are less available when colleagues’ working hours do not overlap. AI may therefore save senior members more time when their junior colleagues are farther away in time.

**H3.** *Junior members’ AI use is associated with higher output of senior members, including senior members who never use the assistant, more so when their time-zone gaps to junior members are wider.*

# 4. Research Design and Methods

## 4.1. Setting and Data Sources

We study a global technology firm from January 2024 to May 2025. Its records cover 75,912 developers in 7,074 teams across 130 offices in 41 countries, and we follow each team monthly for 17 months. We link three kinds of records. Personnel records tell us who is on each team and where they work. AI-use records tell us who uses the assistant and when. Development records count each team’s code and releases. Because all teams use the same development tools, their records share the same format.

Online Appendix Figure OA1 shows that most teams adopt the assistant during the study period, 4,947 of the 7,074 teams (70%) by May 2025. Development activity grows over the same months, including a firm-wide jump in review requests in September 2024. Because we compare teams in the same month, such firm-wide changes drop out of our estimates. Developers cluster in two hubs. Online Appendix Figure OA2 shows that 75% work in the UTC+5:30 and UTC+8 time zones, mostly in India and China. The two hubs are 2.5 hours apart, and India is 5.5 hours ahead of the United Kingdom. Teams have a median of 10 members.

Because our argument concerns junior developers who wait for senior colleagues, we define a team’s senior members as all developers at its highest job level and its junior members as everyone else. Job levels run from 0 to 5, and the top level is 3 or 4 in 84% of teams. Senior members have served at the firm for 7.3 years on average and junior members for 3.6 years. In 479 teams, or 6.8%, the top level is 0, which also covers members without a recorded level, such as contractors. Every member of these teams counts as senior. Senior and junior developers tend to work in different places. Online Appendix Figure OA2, panel (b), shows that offices at UTC+5:30 or UTC+8 hold 79% of junior memberships but only 66% of senior memberships. As a result, many junior developers work hours away from senior colleagues.

We measure team composition once, in January 2024, before any team in our sample adopts the assistant. Personnel records from that month provide each developer’s team, office, job level, and start date. From them, we compute each team’s pairwise time-zone gaps and physical distances, identify its senior members, and measure how long members have worked at the firm. The one exception is team size, which we take from a separate monthly series defined in Appendix A.

## 4.2. How Developers Obtain Answers

A developer writes code and saves it to the team’s shared repository. Each save is a submission, which GitHub calls a commit. The developer then asks a colleague to check the changes through a review request, which GitHub calls a pull request. The reviewer may ask for revisions. After review, the team merges the changes into the shared software, tests them, and releases the update (Forsgren et al., 2018).

While writing code, a developer may need an answer from a colleague, such as why a module behaves a certain way or how a project rule applies. A few senior members are the most likely to know such answers. As one developer told us in an informal interview, “only a few seniors have the expertise to know how to modify a specific piece of code.” Without the assistant, the developer waits for a colleague’s working hours, as Section 3.1 describes. With the assistant, the developer obtains an answer from the team’s code, tests, and documentation and from firm policies, then continues working. Anyone in the firm, junior or senior, may have written these sources.

## 4.3. The AI Coding Assistant

The assistant is built into the tools developers use to write code, and it helps in two ways. Like predictive text, it suggests the next line or block of code as the developer types. Developers can also ask it questions in plain language. Using the project’s files and rules, it can explain unfamiliar code, suggest changes, write tests, or check changes against the team’s standards. Developers decide whether to accept, edit, or ignore each suggestion, and they remain responsible for the result. Any change the assistant suggests still goes through the firm’s usual review, testing, and release steps.

The firm introduced the assistant in early 2024, and using it is voluntary. By May 2025, 46% of the developers in adopting teams have used it. Use spreads within teams, from 21% of members in the first month to 61% a year later. Developers who start rarely stop. Online Appendix Figure OA1, panel (a), shows that 98% use it again the next month. Over time, developers may also switch to newer models, for example from GPT-4 to GPT-4o. The records show who uses the assistant each month but omit what developers ask and which suggestions they accept.

Figure 1 shows two ways a junior developer can use the assistant. In panel (a), the senior member is offline, and the developer asks why the code allows only three retries. In panel (b), the developer checks a change against the firm’s coding policy before asking for review.

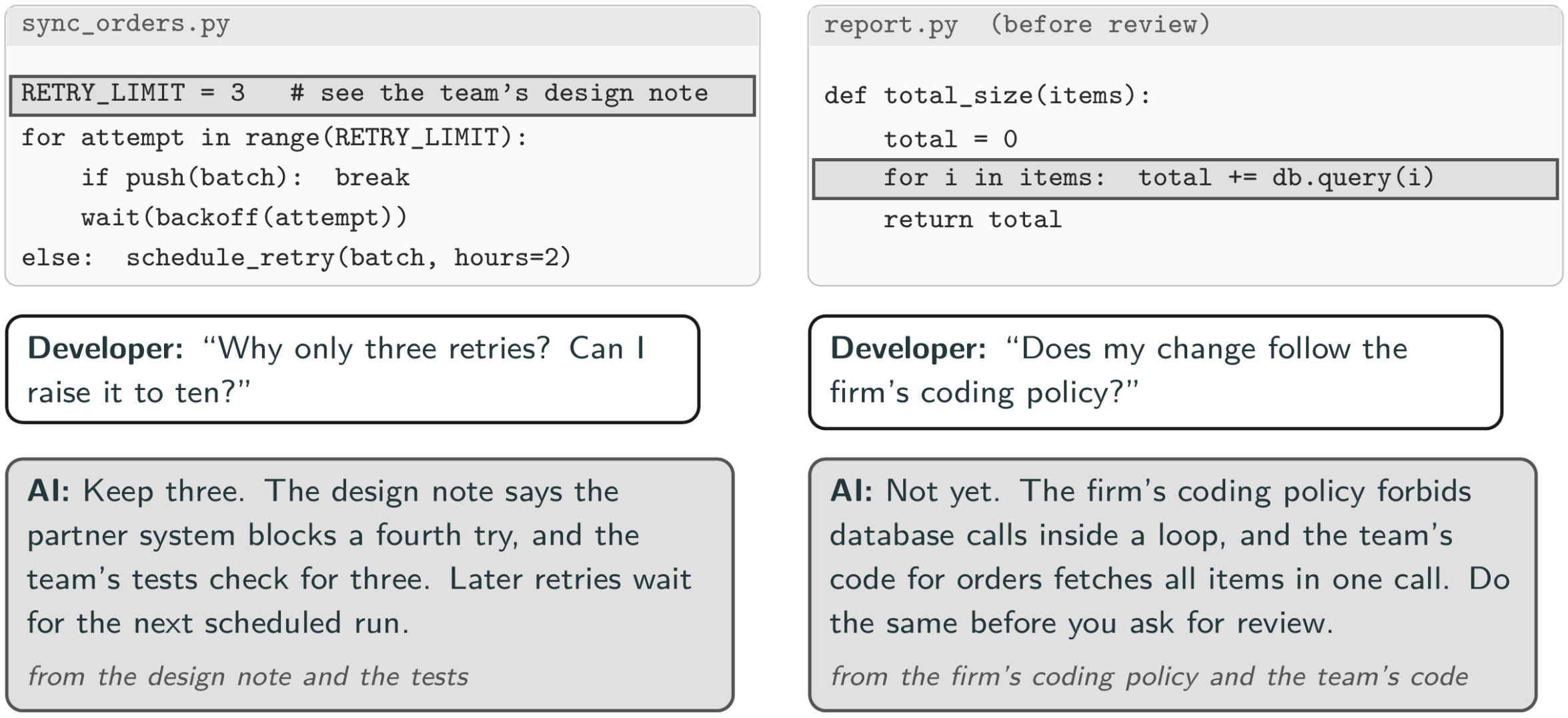

(a) Junior developer, senior offline

(b) Junior developer, self-review

**Figure 1. Junior Developers’ Uses of an AI Coding Assistant**

Notes. The panels are illustrative exchanges written for this paper, not firm records.

## 4.4. Measures

### 4.4.1. Adoption and Team Outcomes

A team counts as an adopter from the first month any of its members uses the assistant. The adoption indicator $Adoption_{it}$ equals one from that month on and zero before. The indicator stays at one even in months without use. In our estimates, teams that adopt after May 2025 are treated as never-adopt teams.

We measure output at the two stages. The first outcome is contributions, $Contribution_{it}$ for team $i$ in month $t$, which counts submissions plus review requests. Both counts are activity-based indicators of software engineering productivity because they capture two steps in the workflow: recording code changes and handing them off for review (Demirer et al., 2026).[1] The second outcome is software releases, $Release_{it}$ for team $i$ in month $t$. Releases capture the final stage and count only work that passes review and testing. We therefore use them as our main measure of productivity.[2] Half of team-months record no release. Because of these zeros, we log counts as $\ln(1+x)$ and write it as $\log(x)$.

Contributions can rise because active developers contribute more often, because more team members contribute, or both. To tell these apart, we measure participation, $MembersContributing_{it}$, the share of team $i$’s members who contribute in month $t$. Months with no recorded activity count as zero. Because output can also change as teams grow or gain experience, our team models control for team size and members’ average tenure at the firm. Appendix A defines all variables.

#### 4.4.2. Dispersion Measures and Controls

We compute time-zone gaps and physical distances pair by pair and average over the team, because both describe pairs of people. For every pair of members, the time-zone gap is the difference in hours between their offices’ clocks on standard time, counted the short way around the 24-hour clock. Offices at UTC−8 and UTC+12 are four hours apart across the date line. Two members in the same office have a gap of zero. We measure $TimeZoneGap_i$ as the average of these pairwise gaps across all pairs of team $i$’s members. For example, a four-person team with three members in London (UTC+0) and one in Bangalore (UTC+5:30) has six pairs. Three London–Bangalore pairs are each 5.5 hours apart, and three London–London pairs have no gap. Its time-zone gap is 2.75 hours.

We build physical distance the same way. For every pair of members, we take the great-circle distance in miles between their offices, the shortest route along the earth’s surface. Physical distance $Distance_i$ averages these distances across all pairs of team $i$’s members. Office count $Offices_i$ is the number of team $i$’s offices. We hold distance and office count fixed because teams across more time zones also tend to cover longer distances and more offices (O’Leary & Cummings, 2007). Equation (1) writes out both averages, grouping member pairs by the pair of offices they work in.

[1] Developers can group several submissions into one review request or wait to request review, so the two counts can grow at different rates. A review request records the handoff. The count leaves open whether the review was completed, how much time it took, and whether the developer sought informal help.

[2] The firm reports releases per developer each month, so we multiply by team size to compute team releases.

$$
\begin{aligned}
TimeZoneGap_i &= (\textstyle\sum_s \sum_{r>s} n_s n_r \, Hours_{sr})/(N(N-1)/2), \\
Distance_i &= (\textstyle\sum_s \sum_{r>s} n_s n_r \, Miles_{sr})/(N(N-1)/2),
\end{aligned}
\tag{1}
$$

In Equation (1), $n_s$ and $n_r$ are the numbers of team $i$’s members at offices s and r, and N is the number of listed members. $Hours_{sr}$ and $Miles_{sr}$ are the offices’ time-zone gap and physical distance, with $Hours_{sr} = \min(|UTC_s - UTC_r|, 24 - |UTC_s - UTC_r|)$ for standard-time clock offsets $UTC_s$ and $UTC_r$. The numerator sums the gap or distance for every pair of members in different offices, and the denominator $N(N-1)/2$ counts all pairs of members, including pairs in the same office, which contribute zero. Teams in a single office, including one-member teams, have a gap and distance of zero.

To test whether access to senior members matters, we build pairwise measures that involve these members. $GapToSeniors_i$ and $DistanceToSeniors_i$ average the time-zone gap and distance over every pairing of a member of team $i$ with a senior member, including senior members paired with one another and with themselves. Separate averages cover senior-junior pairs, with one senior and one junior member, and junior-junior pairs, with two junior members. For example, a team with one senior member at UTC+8 and four junior members at UTC+0 has four senior-junior pairs, each eight hours apart, and six junior-junior pairs with no gap. Its senior-junior gap is eight hours, and its junior-junior gap is zero.

### 4.4.3. Developer-Level Measures

To see who gains within a team, we follow each of the 44,864 junior developers month by month, coding activity before a developer’s start date as zero. For developer $j$ in month $t$, we count contributions, submissions, and review requests as $Contribution_{jt}$, $Submission_{jt}$, and $ReviewRequest_{jt}$. $JuniorAIUse_{jt}$ indicates whether developer $j$ uses the assistant in month t. A senior panel follows the 12,439 senior members of the same 6,071 teams for all 17 months. In this panel, $JuniorAIUse_{jt}$ equals one in months when at least one junior member of senior member $j$’s team uses AI. To test H2 and H3, the junior and senior panels measure the same treatment, junior members’ AI use.

We measure each developer’s visibility in the team by contribution share and rank. Contribution share $ContributionShare_{jt}$ is developer $j$’s share of the team’s contributions in month $t$. The rank indicator $TopContributor_{jt}$ equals one when developer $j$ contributes the most in the team in month t. If several developers tie for the top amount, each counts as the top contributor. To see whether developers far from senior members in time zone continue working while senior colleagues are offline, we measure how steady their work is. Weekly output variation $WeeklyVariation_{jt}$ is the standard deviation of developer $j$’s weekly contribution totals within month $t$. Lower values mean steadier work.

Unlike the team measures, which average over pairs of members, the developer measures give each developer a single gap and a single distance to the team’s senior members. $HoursToSenior_j$ is the time-zone gap between developer $j$ and the senior members’ average clock offset, and $MilesToSenior_j$ is the distance in miles from developer $j$ to the senior members’ average latitude and longitude. For example, a junior developer at UTC+0 whose team has senior members at UTC+6 and UTC+8 is seven hours from them. For senior member j, $HoursToJunior_j$ and $MilesToJunior_j$ are the mean time-zone gap and physical distance to the team’s junior members.

## 4.5. Sample and Descriptive Statistics

The sample excludes teams with developers who belong to more than one team and teams with missing location data, leaving 7,074 teams and 120,258 team-months. Because adoption is voluntary, adopters may differ from other teams in ways that also affect output. Online Appendix Table OA1 shows that before matching, adopters span longer distances and more offices. As a check, we build a matched sample using coarsened exact matching (CEM; Iacus et al., 2012). CEM makes teams alike before adoption by placing them in the same fifth of the distribution on mean tenure, releases, physical distance, time-zone gap, and office count. After matching, every absolute difference is below 0.10 standard deviations, and the average physical distance difference falls from 0.372 to 0.001. The matched sample has 6,816 teams, 4,758 of them adopters, and each team keeps a fixed matching weight across months. Table 2 describes both samples.

Figure 2 shows that teams differ in both time-zone gaps and adoption dates. In panel (a), about 59% of teams work within a single time zone, whereas the other 41% span several and may share fewer working hours. Panel (b) shows that adoption dates spread across the study period. Senior-junior gaps vary too. Among the 6,071 teams that have both, the senior-junior gap is zero in 55%, under four hours in 34%, and four hours or more in 11%. Where the gap is positive, it averages 2.8 hours.

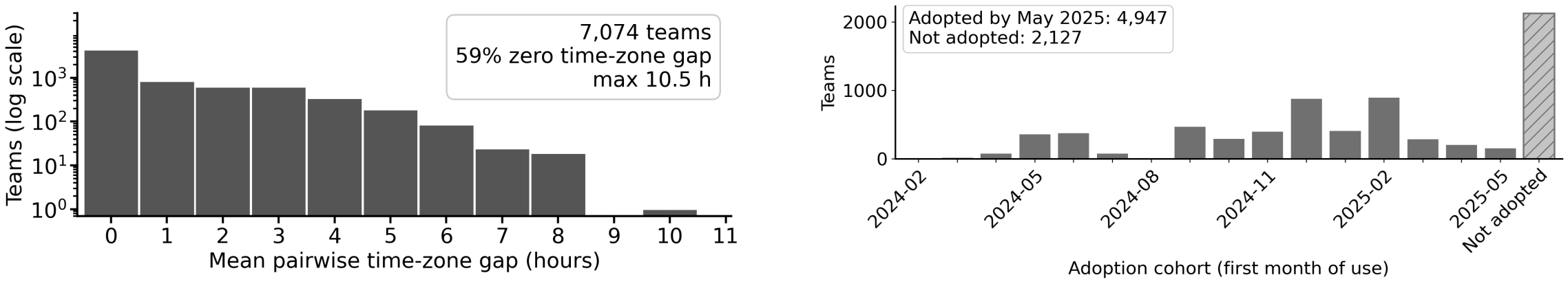

(a) Team time-zone gap

(b) Adoption cohort distribution

**Figure 2. Sample Characteristics**

Notes. Panel (a) groups teams by mean pairwise time-zone gap. Panel (b) counts teams by first month of use. The hatched bar marks the 2,127 teams that do not use the assistant by May 2025.

**Table 2. Descriptive Statistics**

*Panel A. Team-level variables*

| | Full Sample | | | | CEM Sample | | | |
| --- | --- | --- | --- | --- | --- | --- | --- | --- |
| Variable | Mean | SD | Min | Max | Mean | SD | Min | Max |
| $Adoption_{it}$ | 0.28 | 0.45 | 0.00 | 1.00 | 0.28 | 0.45 | 0.00 | 1.00 |
| $\log(Release_{it})$ | 3.45 | 3.55 | 0.00 | 13.23 | 3.44 | 3.55 | 0.00 | 13.23 |
| $\log(Contribution_{it})$ | 2.16 | 2.18 | 0.00 | 9.00 | 2.15 | 2.18 | 0.00 | 9.00 |
| $MembersContributing_{it}$ | 0.25 | 0.30 | 0.00 | 1.00 | 0.25 | 0.30 | 0.00 | 1.00 |
| $\log(TimeZoneGap_i)$ | 0.46 | 0.63 | 0.00 | 2.44 | 0.46 | 0.63 | 0.00 | 2.44 |
| $\log(Distance_i)$ | 4.69 | 3.14 | 0.00 | 8.97 | 4.62 | 3.17 | 0.00 | 8.97 |
| $\log(Offices_i)$ | 1.15 | 0.37 | 0.69 | 3.18 | 1.15 | 0.37 | 0.69 | 3.18 |
| $\log(GapToSeniors_i)$ | 0.45 | 0.63 | 0.00 | 2.48 | 0.45 | 0.64 | 0.00 | 2.48 |
| $\log(DistanceToSeniors_i)$ | 4.59 | 3.12 | 0.00 | 9.05 | 4.52 | 3.15 | 0.00 | 9.05 |
| $\log(MeanTenure_{it})$ | 7.20 | 1.37 | 0.00 | 8.79 | 7.21 | 1.38 | 0.00 | 8.79 |
| $\log(HeadCount_{it})$ | 2.33 | 0.48 | 0.69 | 5.06 | 2.31 | 0.48 | 0.69 | 5.06 |

*Panel B. Developer-level variables (junior developers)*

| | $N$ | Mean | SD | P25 | P75 |
| --- | --- | --- | --- | --- | --- |
| $\log(Contribution_{jt})$ | 762,688 | 0.77 | 1.37 | 0.00 | 1.10 |
| $\log(Submission_{jt})$ | 762,688 | 0.58 | 1.17 | 0.00 | 0.00 |
| $JuniorAIUse_{jt}$ | 762,688 | 0.11 | 0.32 | 0.00 | 0.00 |
| $ContributionShare_{jt}$ | 762,688 | 0.07 | 0.18 | 0.00 | 0.03 |
| $\log(HoursToSenior_j)$ | 762,688 | 0.47 | 0.75 | 0.00 | 1.04 |
| $\log(MilesToSenior_j)$ | 762,688 | 4.13 | 3.54 | 0.00 | 7.60 |

Notes. This table examines the distributions of the team-level and developer-level variables. Time-zone gaps are in hours, tenure in days, and physical distances in miles. Developer gaps and distances are measured from the senior group’s mean location. $Log(x)=ln(1+x)$.

# 5. Team-Level Results

## 5.1. AI Adoption and Team Output

We first estimate how team output changes after adoption. We compare each team’s output before and after it starts using the assistant, using output from teams that have not yet adopted or do not adopt during the study period in the same months. Equation (2) formalizes this comparison:

$$\log(Y_{it}) = \beta_1 \, Adoption_{it} + \gamma' Controls_{it} + \alpha_i + \delta_t + \varepsilon_{it} \tag{2}$$

In Equation (2), $Y_{it}$ denotes releases or contributions for team $i$ in month $t$. Team fixed effects $\alpha_i$ account for persistent differences in expertise, recorded composition, and project characteristics. Year-month fixed effects $\delta_t$ account for firm-wide monthly changes, including seasonality. $Controls_{it}$ contains $\log(MeanTenure_{it})$ and $\log(HeadCount_{it})$. The coefficient $\beta_1$ is a difference-in-differences (DiD) estimate of the effect of adoption. We estimate the equation by ordinary least squares, use the matching weights in the matched sample, and cluster standard errors by team. Table 3 reports adoption coefficients of 0.066 and 0.075 for releases (both $p < 0.10$) and 0.655 and 0.622 for contributions (both $p < 0.001$) in the full and matched samples, respectively. Using the displayed coefficients, these estimates translate into increases of 6.8% and 7.8% for releases and 92.5% and 86.3% for contributions.

**Table 3. Estimated Effects of AI Adoption on Team Output**

| DV | $\log(Release_{it})$ | | $\log(Contribution_{it})$ | |
| --- | --- | --- | --- | --- |
| Sample | Full | CEM | Full | CEM |
| | (1) | (2) | (3) | (4) |
| $Adoption_{it}$ | $0.066^{+}$ | $0.075^{+}$ | $0.655^{***}$ | $0.622^{***}$ |
| | (0.038) | (0.041) | (0.019) | (0.023) |
| $\log(MeanTenure_{it})$ | $0.216^{***}$ | $0.182^{***}$ | $0.188^{***}$ | $0.176^{***}$ |
| | (0.028) | (0.029) | (0.019) | (0.023) |
| $\log(HeadCount_{it})$ | $1.142^{***}$ | $1.159^{***}$ | $0.234^{***}$ | $0.207^{***}$ |
| | (0.105) | (0.108) | (0.038) | (0.044) |
| No. of teams | 7,074 | 6,816 | 7,074 | 6,816 |
| No. of observations | 120,258 | 115,872 | 120,258 | 115,872 |
| Adjusted $R^2$ | 0.632 | 0.654 | 0.792 | 0.785 |
| Team and year-month FE | Yes | Yes | Yes | Yes |

Notes. This table examines effects of AI adoption on $\log(Release_{it})$ in columns (1) and (2) and $\log(Contribution_{it})$ in columns (3) and (4). Odd columns use the full sample and even columns use the matched sample with fixed team-level CEM weights. Observations are team-months in the January 2024–May 2025 study period. $Log(x)=ln(1+x)$. All models include $\log(MeanTenure_{it})$, $\log(HeadCount_{it})$, and team and year-month fixed effects (FE). The table reports the coefficients on these controls. Team-clustered standard errors are in parentheses. We convert the adoption coefficient

$\beta$ to a percentage using $100[\exp(\beta) - 1]$, which gives the estimated percentage change in the geometric mean of one plus the outcome count. + $p<0.10$, *** $p<0.001$.

The estimates assume that, without adoption, adopting and comparison teams would have followed parallel trends. To assess the plausibility of this assumption, Figure 3 plots monthly estimates relative to the month immediately before adoption (month −1). Before adoption, the release estimates for months −8 to −2 are jointly indistinguishable from zero in both the full and matched samples, which supports the plausibility of parallel trends. After adoption, the estimated gains in releases grow. The estimates for months 4–8 are significantly larger than those for months 0–3. This timing is consistent with AI use spreading within teams over the same period (Online Appendix Figure OA1, panel (a)).

We address two concerns. First, use is voluntary, so teams anticipating larger gains may adopt earlier. Online Appendix Table OA2 shows that prior contributions predict adoption in the following month. At a given physical distance, however, teams with wider time-zone gaps adopt later, although H1 predicts that they gain more. Online Appendix Table OA3 shows that early adopters are more active at baseline but have time-zone gaps similar to those of later adopters. Within adopting teams, users are less likely than nonusers to be senior but also have similar time-zone gaps. Team fixed effects absorb these stable differences, matching balances observable traits, and the month-by-month estimates test for differential pre-trends. Second, with staggered adoption, conventional two-way fixed-effects estimates can use already-adopting teams as controls. When treatment effects vary over time, these comparisons can distort the pooled estimate (Goodman-Bacon, 2021; Sun & Abraham, 2021). Figure 3 therefore also reports the Callaway–Sant’Anna estimator (Callaway & Sant’Anna, 2021), which compares each adoption cohort only with teams that never use the assistant during the study period. Its estimates show the same growth in release gains after adoption.

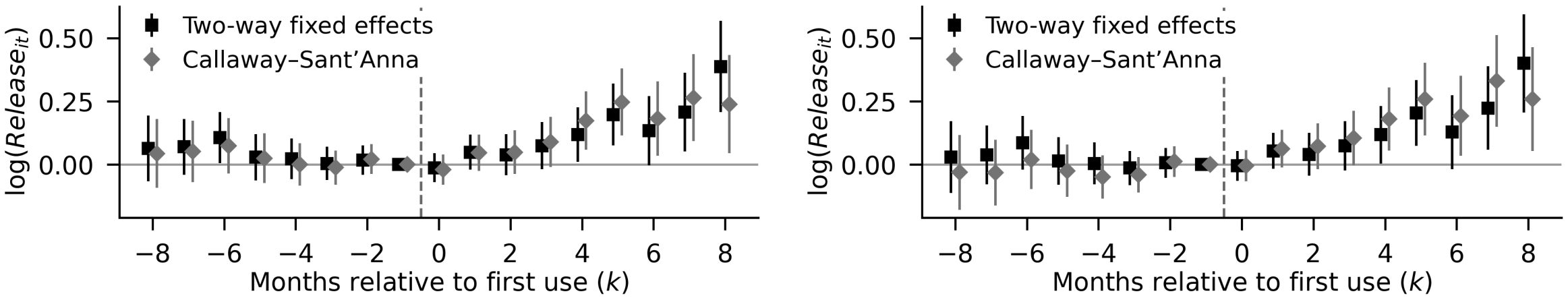

(a) Full sample

(b) Matched sample

**Figure 3. Releases Before and After AI Adoption**

**Notes.** Event time k counts months from first use ($k=0$), and estimates are relative to $k=-1$. The two-way fixed-effects model replaces $Adoption_{it}$ in Equation (2) with indicators for $k=-8$ to 8, pooling more distant months at the endpoints. It assigns teams that never use the assistant during the study period to $k=-1$ and keeps the controls and fixed effects of Equation (2). Callaway–Sant’Anna estimates are event-time averages of group-time estimates that compare each adoption cohort with these teams. They use doubly robust estimation with $\log(MeanTenure_{it})$ as a covariate and a universal base period. Estimates for $k=-8$ to $-2$ are jointly insignificant ($p=0.32$ in panel (a) and 0.38 in panel (b)). Bars are pointwise 95% confidence intervals from team-clustered standard errors. The dashed line separates $k=-1$ from $k=0$. Panels (a) and (b) use the full and CEM samples.

Online Appendix Figure OA3 reports corresponding estimates for contributions and participation. Online Appendix Table OA4 separates contributions into submissions and review requests. Adoption raises team submissions by 66.4% and review requests by 109.2%, creating substantially more work for review, often handled by senior members. Despite this increase in review work, releases also rise. This pattern suggests that senior members’ work may have changed as well. In Section 6, we examine whether junior members’ AI use coincides with changes in output by senior members, including those who do not use the assistant.

## 5.2. Time-Zone Gaps and the Gains from AI

H1 predicts that teams with wider time-zone gaps gain more from AI, because the assistant’s answers are more valuable when colleagues are harder to reach. Because each team’s gap is fixed, the test compares adoption gains across teams with different gaps. Equation (3) lets the effect of adoption depend on the team’s time-zone gap and, separately, on its physical distance and office count:

$$
\begin{aligned}
\log(Y_{it}) = {} & Adoption_{it} \times [\beta_1 \log(TimeZoneGap_i) + \beta_2 \log(Distance_i) + \beta_3 \log(Offices_i)] \\
& + \beta_4\, Adoption_{it} + \gamma' Controls_{it} + \alpha_i + \delta_t + \varepsilon_{it}
\end{aligned}
\tag{3}
$$

In Equation (3), $\beta_1$ describes how the adoption effect changes with the time-zone gap, $\beta_2$ how it changes with physical distance, and $\beta_3$ how it changes with office count. $\beta_4$ gives the adoption effect when the three logged moderators equal zero, and the net adoption effect of a team adds the interactions at its own values to $\beta_4$. A positive time-zone slope means larger adoption gains in teams with wider gaps, as H1 predicts. Controls, weights, and standard errors follow Equation (2).

Table 4 shows positive time-zone interactions for both outcomes and null effects for physical distance. For a one-standard-deviation wider time-zone gap, the adoption effect is 9% larger for releases and 18%–20% larger for contributions. Compared with a team in one time zone, the adoption effect is 10% larger for releases and 20% larger for contributions in a team whose members are one hour apart on average. Separating contributions also shows where the added review work goes. Online Appendix Table OA4 shows that submission gains rise with the time-zone gap, whereas review-request gains shrink with it. The extra work reaching reviewers is therefore smallest in teams whose members share the fewest working hours. For team design, the release pattern suggests AI may reduce the cost of coordinating across wider time-zone gaps, though we do not observe firms changing team composition.

**Table 4. Estimated Effects of AI Adoption on Output by Time-Zone Gap and Physical Distance**

| DV | $\log(Release_{it})$ | | $\log(Contribution_{it})$ | |
| --- | --- | --- | --- | --- |
| Sample | Full | CEM | Full | CEM |
| | (1) | (2) | (3) | (4) |
| $Adoption_{it} \times \log(TimeZoneGap_i)$ | $0.140^{+}$ | $0.140^{+}$ | $0.263^{***}$ | $0.287^{***}$ |
| | (0.078) | (0.079) | (0.039) | (0.040) |
| $Adoption_{it} \times \log(Distance_i)$ | −0.023 | −0.025 | −0.017 | −0.016 |
| | (0.021) | (0.021) | (0.011) | (0.011) |
| $Adoption_{it} \times \log(Offices_i)$ | 0.264 | 0.275 | $-0.521^{***}$ | $-0.576^{***}$ |
| | (0.175) | (0.181) | (0.090) | (0.093) |
| $Adoption_{it}$ | −0.198 | −0.189 | $1.231^{***}$ | $1.244^{***}$ |
| | (0.141) | (0.145) | (0.075) | (0.078) |
| $\log(MeanTenure_{it})$ | $0.220^{***}$ | $0.185^{***}$ | $0.184^{***}$ | $0.171^{***}$ |
| | (0.028) | (0.029) | (0.019) | (0.023) |
| $\log(HeadCount_{it})$ | $1.132^{***}$ | $1.149^{***}$ | $0.243^{***}$ | $0.218^{***}$ |
| | (0.105) | (0.108) | (0.038) | (0.044) |
| No. of teams | 7,074 | 6,816 | 7,074 | 6,816 |
| No. of observations | 120,258 | 115,872 | 120,258 | 115,872 |
| Adjusted $R^2$ | 0.633 | 0.654 | 0.793 | 0.786 |
| Team and year-month FE | Yes | Yes | Yes | Yes |

Notes. This table examines how AI adoption affects output across time-zone gaps and physical distance. Columns (1)–(2) model $\log(Release_{it})$ and columns (3)–(4) $\log(Contribution_{it})$. Log(x), controls, fixed effects, weights, the study period, and standard errors follow Table 3. $Adoption_{it}$ is interacted jointly with $\log(TimeZoneGap_i)$, $\log(Distance_i)$, and $\log(Offices_i)$. + $p<0.10$, *** $p<0.001$.

Two checks test whether the time-zone interactions reflect trends before adoption or a few extreme teams. Online Appendix Figure OA4 shows no differential trend by time-zone gap before adoption, and the pre-adoption interactions are jointly insignificant. Online Appendix Table OA5 caps or drops extreme release counts and removes the team with the most releases, and the release estimates stay close to those in Tables 3 and 4.

Because teams that expect larger gains may adopt first, we instrument adoption with peer adoption in the same department, $DeptShare_{it}$, and in the same office, $OfficeShare_{it}$. Teams in a department often adopt the assistant together. For example, 40% of adopting teams begin in their department’s peak adoption month. First-stage F statistics in Table 5 exceed 4,800. The instruments are valid if peer adoption affects how the gain varies with the time-zone gap only through the team’s own adoption. The assistant answers questions about the code a developer works on, so another team’s use helps a team’s members in distant time zones only once those members use it themselves. The instrumented time-zone interaction for releases is positive under both instruments. At one standard deviation wider, the adoption effect on releases is 17%–18% larger with $DeptShare_{it}$ and 15%–18% larger with $OfficeShare_{it}$. These estimates are consistent with H1.

Time-zone gaps often go together with other boundaries. A junior developer in another time zone may also be in another department, work for a vendor, or work in a non-English-speaking country. Online Appendix Table OA6 adds to Equation (3) the interactions of adoption with indicators for teams that span departments, vendor and client staff, or English- and non-English-speaking countries. The time-zone interaction remains positive for both outcomes. In teams spanning English- and non-English-speaking countries, the adoption effect is larger for contributions but smaller for releases. Language barriers may add coordination costs at review and release even as members contribute more.

**Table 5. Instrumented Time-Zone Interactions for Teams**

| DV | $\log(Release_{it})$ | | | |
|---|---|---|---|---|
| Sample | Full | CEM | Full | CEM |
| | (1) | (2) | (3) | (4) |
| $Adoption_{it} \times \log(TimeZoneGap_i)$ | $0.260^{*}$ | $0.243^{+}$ | $0.225^{+}$ | $0.258^{+}$ |
| | (0.119) | (0.127) | (0.129) | (0.139) |
| $Adoption_{it} \times \log(Distance_i)$ | $-0.059^{+}$ | $-0.063^{+}$ | $-0.058$ | $-0.072^{*}$ |
| | (0.032) | (0.033) | (0.036) | (0.036) |
| $Adoption_{it} \times \log(Offices_i)$ | $0.692^{*}$ | $0.804^{**}$ | $0.775^{**}$ | $0.863^{**}$ |
| | (0.283) | (0.306) | (0.295) | (0.321) |
| $Adoption_{it}$ | $-0.392$ | $-0.445^{+}$ | $-0.721^{*}$ | $-0.858^{**}$ |
| | (0.241) | (0.251) | (0.305) | (0.313) |
| $\log(MeanTenure_{it})$ | $0.217^{***}$ | $0.188^{***}$ | $0.214^{***}$ | $0.178^{***}$ |
| | (0.028) | (0.030) | (0.028) | (0.030) |
| $\log(HeadCount_{it})$ | $1.121^{***}$ | $1.121^{***}$ | $1.143^{***}$ | $1.151^{***}$ |
| | (0.109) | (0.112) | (0.111) | (0.115) |
| Instrument | $DeptShare_{it}$ | | $OfficeShare_{it}$ | |
| First-stage F | 9,641 | 7,079 | 6,192 | 4,855 |
| No. of teams | 6,733 | 6,495 | 6,733 | 6,495 |
| No. of observations | 114,461 | 110,415 | 114,461 | 110,415 |
| Team and year-month FE | Yes | Yes | Yes | Yes |

Notes. This table examines whether the time-zone interactions for teams hold when peer adoption instruments AI adoption. $DeptShare_{it}$ is the share of other teams in team $i$’s department that have adopted the assistant by month $t$, and $OfficeShare_{it}$ is the same share in team $i$’s office. All columns use two-stage least squares to estimate the model of Table 4 for $\log(Release_{it})$, with the full sample in columns (1) and (3) and the CEM sample in columns (2) and (4), each without teams that share their department or office with no other team. A team’s department and office are those of most of its members. The first stage predicts $Adoption_{it}$ and its interactions with the model’s moderators from the instrument and its interactions with them. The first-stage F is the Sanderson–Windmeijer conditional F for the time-zone interaction. Controls, weights, fixed effects, and team-clustered standard errors follow Table 4. The coefficient on $\text{Adoption}_{it}$ is the estimated adoption effect when $\log(\text{TimeZoneGap}_i)$, $\log(\text{Distance}_i)$, and $\log(\text{Offices}_i)$ are all zero. Because no team has this combination, the coefficient should not be interpreted as the average adoption effect. $^{+}$ $p<0.10$, $^{*}$ $p<0.05$, $^{**}$ $p<0.01$, $^{***}$ $p<0.001$.

To further address concerns that time-zone gaps capture other team traits, we use daylight-saving clock changes and public holidays. National calendars set these dates, so they change shared hours for reasons unrelated to how a team formed or what it expects to gain from AI. From March through October, clock changes narrow the gap to senior members in 1,888 teams and widen it in 204. If adoption is more valuable when gaps are wider, the adoption-by-gap slope should be smaller in these months. Online Appendix Table OA7 shows that, per standard deviation of the logged gap to senior members, the adoption effect on releases is 8.6% smaller in these months. This difference comes from the teams whose gaps change. For contributions and participation, teams with changing and fixed gaps show a null difference. Online Appendix Table OA8 uses each team’s clock changes and reports larger release gains when clocks widen the gap and an insignificant interaction when they narrow it.

Public holidays that fall in some members’ countries while the rest of the team works also leave those at work waiting for answers. These holidays total 0.55 days per member in the average team-month. In the full sample, one such day instead of none raises the adoption effect on releases by 10.2%, on contributions by 7.7%, and on participation by 5.8% of the mean share. In the matched sample, the release interaction is insignificant. These results are consistent with AI being more valuable when team members share fewer working hours.

## 5.3. Mechanisms

### 5.3.1. Timely Access to Senior Expertise

If the gains come from access to expertise, what should matter is the gap between junior members and the senior members who hold that expertise. The gap among junior members, who tend to know similar things, should matter less (Garicano, 2000). To test this prediction, Equation (4) lets the effect of adoption depend on the senior-junior and junior-junior gaps and distances of Section 4.4.2 at once. These group averages replace the team-wide averages of Section 5.2.

$$
\begin{gathered}
\log(Y_{it}) = Adoption_{it} \times [\beta_1 \log(SeniorJuniorGap_i) + \beta_2 \log(JuniorJuniorGap_i)] \\
+ Adoption_{it} \times [\theta_1 \log(SeniorJuniorDistance_i) + \theta_2 \log(JuniorJuniorDistance_i) + \\
\theta_3 \log(Offices_i)] + \beta_3 Adoption_{it} + \gamma' Controls_{it} + \alpha_i + \delta_t + \varepsilon_{it}
\end{gathered} \tag{4}
$$

In Equation (4), $SeniorJuniorGap_i$ and $SeniorJuniorDistance_i$ average only team $i$’s senior-junior pairs, and $JuniorJuniorGap_i$ and $JuniorJuniorDistance_i$ only pairs of two junior members. As in Equation (3), $\theta_3$ captures the office-count interaction, $\beta_3$ gives the adoption effect when the logged moderators equal zero, and the controls and fixed effects follow Equation (2). The distance interactions control for the physical distance between the members of the same pairs. Both categories’ coefficients capture effects on the team’s overall output.

Table 6 shows positive senior-junior gap interactions for releases and contributions and null effects for junior-junior gaps. For a one-standard-deviation wider senior-junior gap, the adoption effect is 20%– 22% larger for releases and 15%–18% larger for contributions. The senior-junior and junior-junior slopes differ significantly for releases in both samples and for contributions in the matched sample. Among the distance controls, a wider senior-junior distance lowers the gains for both outcomes. The assistant shortens the wait for answers across time zones, but the costs of physical distance, such as travel to meet in person, remain (Olson & Olson, 2000). The gains are therefore larger when senior and junior members sit closer. A wider junior-junior distance raises the release gain, consistent with the assistant answering questions that would otherwise wait for a junior peer in another office. This pattern points to a specific design margin: time-zone separation matters most when junior members are far from senior expertise, not simply when any two team members are far apart. AI may therefore make it easier to pair junior and senior colleagues across time zones.

**Table 6. Estimated Effects of AI Adoption on Output by Hierarchical Relationship**

| DV | $\log(Release_{it})$ | | $\log(Contribution_{it})$ | |
| --- | --- | --- | --- | --- |
| Sample | Full | CEM | Full | CEM |
| | (1) | (2) | (3) | (4) |
| $Adoption_{it} \times \log(SeniorJuniorGap_i)$ | $0.275^{**}$ | $0.289^{**}$ | $0.211^{***}$ | $0.239^{***}$ |
| | (0.094) | (0.096) | (0.049) | (0.051) |
| $Adoption_{it} \times \log(JuniorJuniorGap_i)$ | −0.111 | −0.132 | 0.078 | 0.071 |
| | (0.108) | (0.110) | (0.056) | (0.058) |
| $Adoption_{it} \times \log(SeniorJuniorDistance_i)$ | $-0.073^{**}$ | $-0.078^{**}$ | $-0.022^{+}$ | $-0.024^{+}$ |
| | (0.024) | (0.025) | (0.013) | (0.013) |
| $Adoption_{it} \times \log(JuniorJuniorDistance_i)$ | $0.053^{*}$ | $0.054^{*}$ | 0.008 | 0.009 |
| | (0.021) | (0.022) | (0.011) | (0.011) |
| $Adoption_{it} \times \log(Offices_i)$ | 0.206 | 0.232 | $-0.567^{***}$ | $-0.606^{***}$ |
| | (0.165) | (0.171) | (0.087) | (0.090) |
| $Adoption_{it}$ | −0.133 | −0.134 | $1.268^{***}$ | $1.273^{***}$ |
| | (0.140) | (0.145) | (0.076) | (0.079) |
| $\log(MeanTenure_{it})$ | $0.217^{***}$ | $0.183^{***}$ | $0.184^{***}$ | $0.172^{***}$ |
| | (0.028) | (0.029) | (0.019) | (0.023) |
| $\log(HeadCount_{it})$ | $1.128^{***}$ | $1.144^{***}$ | $0.240^{***}$ | $0.215^{***}$ |
| | (0.105) | (0.108) | (0.038) | (0.044) |
| No. of teams | 7,074 | 6,816 | 7,074 | 6,816 |
| No. of observations | 120,258 | 115,872 | 120,258 | 115,872 |
| Adjusted $R^2$ | 0.633 | 0.654 | 0.793 | 0.786 |
| Team and year-month FE | Yes | Yes | Yes | Yes |

Notes. This table examines how the effects of AI adoption on output vary with time-zone gaps between senior and junior members and among junior members. Columns, samples, weights, controls, fixed effects, and standard errors follow Table 4. Senior-junior pairs join a senior and a junior member, junior-junior pairs join two junior members, and pairs of two senior members enter neither category. The text evaluates interactions at one standard deviation of the logged senior-junior gap, 0.68. Adding interactions of $Adoption_{it}$ with indicators for the 1,003 teams without junior members and the 1,439

teams with fewer than two juniors keeps the senior-junior interactions at 0.256** and 0.270** for releases and 0.220*** and 0.248*** for contributions. $^{+}$ $p<0.10$, $^{*}$ $p<0.05$, ** $p<0.01$, *** $p<0.001$.

Two checks show that the senior-junior interactions hold under another measure of the gap and another measure of adoption. Online Appendix Table OA9 adds the average gap between each junior member and the nearest senior member, and the results are consistent. Because use spreads within teams after adoption, Online Appendix Table OA10 measures adoption by the logged number of AI users per team-month. The interactions with the average gap to senior members remain positive for both outcomes.

### 5.3.2. Participation Across Time Zones

If AI reduces juniors’ dependence on answers from senior colleagues, it may allow juniors who are farther from seniors in time zone to contribute more. We therefore examine two monthly outcomes. The first is the share of team members who contribute. The second is the average time-zone gap between contributing junior members and the senior group’s mean UTC offset. This second measure is not an individual’s changing distance from a senior. It is a team-month average over the juniors who contribute that month, so it can increase even when the contributor share does not if active juniors are, on average, farther from seniors.

$$
\begin{aligned}
Y_{it} = {} & Adoption_{it} \times [\beta_1 \log(GapToSeniors_i) + \beta_2 \log(DistanceToSeniors_i)] \\
& + \lambda' L_{it} + \gamma' Controls_{it} + \alpha_i + \delta_t + \varepsilon_{it}
\end{aligned}
\tag{5}
$$

In Equation (5), $Y_{it}$ is either the share of team members who contribute in team i and month t or the logged average time-zone gap between active junior contributors and the senior group’s mean UTC offset. This second outcome varies as the set of active junior contributors changes, even though each member’s location is fixed. As in Equation (3), $L_{it}$ collects $Adoption_{it} \times \log(Office_i)$ and $Adoption_{it}$. A positive $\beta_1$ indicates that adoption has a larger effect on the corresponding outcome in teams with wider time-zone gaps.

Table 7 shows that adoption increases the share of members who contribute more in teams with wider gaps to senior members. At a one-standard-deviation wider gap, the estimated adoption effect on the share is 10% larger relative to its mean in the full sample and 11% larger in the matched sample. The estimated adoption effect on the average time-zone gap of active junior contributors is 16% larger in both samples. Because locations are fixed, this increase reflects a shift in which juniors contribute, toward those farther from senior members on average. The coefficient on $Adoption_{it}$ gives the effect at zero gap, distance, and office count, a combination no team has, so the comparison rests on the interactions.

**Table 7. Estimated AI Adoption Effects on Participation Across Time Zones**

| DV | $MembersContributing_{it}$ | | $\log(MeanHoursToSenior_{it})$ | |
| --- | --- | --- | --- | --- |
| Sample | Full | CEM | Full | CEM |
| | (1) | (2) | (3) | (4) |
| $Adoption_{it} \times \log(GapToSeniors_i)$ | $0.040^{***}$ | $0.044^{***}$ | $0.234^{***}$ | $0.238^{***}$ |
| | (0.006) | (0.006) | (0.013) | (0.013) |
| $Adoption_{it} \times \log(DistanceToSeniors_i)$ | −0.003 | $−0.003^{+}$ | $0.010^{***}$ | $0.009^{**}$ |
| | (0.002) | (0.002) | (0.003) | (0.003) |
| $Adoption_{it} \times \log(Offices_i)$ | $−0.092^{***}$ | $−0.094^{***}$ | $−0.117^{***}$ | $−0.115^{***}$ |
| | (0.013) | (0.014) | (0.031) | (0.032) |
| $Adoption_{it}$ | $0.201^{***}$ | $0.198^{***}$ | 0.015 | 0.012 |
| | (0.012) | (0.012) | (0.022) | (0.023) |
| $\log(MeanTenure_{it})$ | $0.025^{***}$ | $0.023^{***}$ | −0.004 | $−0.006^{*}$ |
| | (0.003) | (0.003) | (0.003) | (0.003) |
| $\log(HeadCount_{it})$ | $−0.148^{***}$ | $−0.166^{***}$ | $0.019^{*}$ | 0.015 |
| | (0.008) | (0.009) | (0.009) | (0.009) |
| No. of teams | 7,074 | 6,816 | 7,074 | 6,816 |
| No. of observations | 120,258 | 115,872 | 120,258 | 115,872 |
| Adjusted $R^2$ | 0.767 | 0.765 | 0.775 | 0.775 |
| Team and year-month FE | Yes | Yes | Yes | Yes |

Notes. This table examines how AI adoption changes participation and the time-zone gap between active junior members and senior members. Columns (1) and (2) model $MembersContributing_{it}$ in levels, and columns (3) and (4) $\log(MeanHoursToSenior_{it})$. $MeanHoursToSenior_{it}$ averages the time-zone gaps between the senior members’ mean UTC offset and team $i$’s junior members active in month $t$ and is zero in months without an active junior member. The text evaluates interactions at one standard deviation of $\log(GapToSeniors_i)$, 0.63, and expresses effects on the share relative to its mean, 24.7% in the full sample and 25.0% in the CEM sample. $Adoption_{it}$ and its interactions with the gap and physical distance to senior members and with office count enter jointly. Log(x), samples, weights, controls, fixed effects, and standard errors follow Table 4. $^{+}$ $p<0.10$, $^{*}$ $p<0.05$, $^{**}$ $p<0.01$, *** $p<0.001$.

# 6. Developer-Level Results

## 6.1. Direct and Indirect Effects of Junior Members’ AI Use

H2 predicts that junior members shift toward independent work in months when they use AI, more so when their time-zone gap to senior members is wider. A developer can submit work without a review request, whereas a review request routes work to a colleague. We use these activities as indicators of work completed independently and work that involves colleagues. Equation (6) relates developer activity to AI use and the developer’s gap and distance from senior members:

$$
\begin{aligned}
\log(Y_{jt}) = {} & \beta_1 \, JuniorAIUse_{jt} + \beta_2 \, JuniorAIUse_{jt} \times \log(HoursToSenior_j) \\
& + \beta_3 \, JuniorAIUse_{jt} \times \log(MilesToSenior_j) + \alpha_j + \delta_t + \varepsilon_{jt}
\end{aligned}
\tag{6}
$$

where in Equation (6), $Y_{jt}$ counts the submissions or the review requests of developer $j$ in month $t$, and $\alpha_j$ and $\delta_t$ are developer and year-month fixed effects. The coefficient $\beta_2$ describes how the association of AI use with each activity changes with the developer’s time-zone gap to senior members, and $\beta_3$ describes how it changes with physical distance. A positive $\beta_2$ for submissions and a negative $\beta_2$ for review requests mean that junior developers with wider time-zone gaps to senior members shift more toward independent work when they use AI.

Table 8 shows that junior members’ submissions and review requests are higher in months when they use AI. In those months, junior members make 70.4% more submissions and 92.3% more review requests. The increase in submissions grows with the developer’s time-zone gap to senior members, and the increase in review requests shrinks. At one standard deviation wider, the increase is 6.5% larger for submissions and 7.3% smaller for review requests. As with the senior-junior distance in Table 6, a wider physical distance to senior members lowers the increase in their submissions, holding the time-zone gap fixed. Team-level estimates in Online Appendix Table OA4 show smaller adoption effects on review requests in teams with wider gaps. These estimates are consistent with H2, which predicts that junior members rely less on senior members’ answers.

**Table 8. Junior Members’ Submissions and Review Requests When They Use AI**

| DV | $\log(Submission_{jt})$ | | $\log(ReviewRequest_{jt})$ | |
| --- | --- | --- | --- | --- |
| | (1) | (2) | (3) | (4) |
| $JuniorAIUse_{jt} \times \log(HoursToSenior_j)$ | | $0.085^{***}$ | | $-0.102^{***}$ |
| | | (0.025) | | (0.023) |
| $JuniorAIUse_{jt} \times \log(MilesToSenior_j)$ | | $-0.020^{***}$ | | 0.001 |
| | | (0.005) | | (0.005) |
| $JuniorAIUse_{jt}$ | $0.533^{***}$ | $0.574^{***}$ | $0.654^{***}$ | $0.690^{***}$ |
| | (0.014) | (0.019) | (0.013) | (0.019) |
| No. of observations | 762,688 | 762,688 | 762,688 | 762,688 |
| Adjusted $R^2$ | 0.584 | 0.584 | 0.632 | 0.633 |
| Junior developer and year-month FE | Yes | Yes | Yes | Yes |

Notes. This table examines junior members’ submissions and review requests in months when they use AI and how these outcomes vary with their time-zone gap to senior members. Columns (1) and (2) model $\log(Submission_{jt})$, and columns (3) and (4) model $\log(ReviewRequest_{jt})$. $Log(x)=\ln(1+x)$. Odd columns include $JuniorAIUse_{jt}$. Even columns add their time-zone and physical-distance interactions. All models include developer and year-month fixed effects and use the 762,688 junior developer-months of the developer panel. The text evaluates interactions at one standard deviation of the logged gap, 0.75. Team-clustered standard errors are in parentheses. *** $p<0.001$.

H3 predicts that senior members’ own output rises in months when junior members use AI, more so when their time-zone gap to junior members is wider. We measure senior members’ output by their submissions. We estimate Equation (6) in the senior panel with $\log(HoursToJunior_j)$ and $\log(MilesToJunior_j)$ in place of $\log(HoursToSenior_j)$ and $\log(MilesToSenior_j)$. A positive coefficient on $JuniorAIUse_{jt}$ means that senior members’ output is higher in months when junior members use AI. A positive coefficient on its time-zone interaction means that this gain grows with the gap. Some senior members use the assistant themselves, so their estimates combine their own use with their colleagues’. We therefore estimate the model for the 7,764 senior members who never use the assistant.

Table 9 shows that senior members’ output is higher in months when junior members use AI. In those months, senior members make 11.9% more submissions, and those who never use the assistant make 3.5% more. This gain rises with the senior member’s time-zone gap to junior members. At one standard deviation wider, the gain is 7.0% larger for all senior members and 4.1% larger for those who never use the assistant. As in Table 8, a wider physical distance to junior members lowers this gain. These estimates are consistent with junior colleagues’ use of the assistant freeing senior members’ time for their own work, more so at wider time-zone gaps, as H3 predicts.

**Table 9. Senior Members’ Submissions When Junior Members Use AI**

| DV | $\log(Submission_{jt})$ | | | |
|---|---|---|---|---|
| Sample | All | | Non-users | |
| | (1) | (2) | (3) | (4) |
| $JuniorAIUse_{jt} \times \log(HoursToJunior_j)$ | | $0.091^{***}$ | | $0.054^{**}$ |
| | | (0.019) | | (0.017) |
| $JuniorAIUse_{jt} \times \log(MilesToJunior_j)$ | | $-0.038^{***}$ | | $-0.021^{***}$ |
| | | (0.005) | | (0.005) |
| $JuniorAIUse_{jt}$ | $0.112^{***}$ | $0.261^{***}$ | $0.035^{***}$ | $0.113^{***}$ |
| | (0.011) | (0.026) | (0.009) | (0.026) |
| No. of observations | 211,463 | 211,463 | 131,988 | 131,988 |
| Adjusted $R^2$ | 0.570 | 0.572 | 0.472 | 0.473 |
| Senior developer and year-month FE | Yes | Yes | Yes | Yes |

Notes. This table examines senior members’ submissions in months when junior members use AI and how they vary with the time-zone gap between senior and junior members. Columns (1) and (2) use all 12,439 senior members of the 6,071 teams in the developer panel, and columns (3) and (4) use the 7,764 senior members who never use the assistant during the study period. $JuniorAIUse_{jt}$ equals one in months when at least one junior member of senior member $j$’s team uses AI. Even columns add their interactions with $\log(HoursToJunior_j)$ and $\log(MilesToJunior_j)$, senior member $j$’s mean time-zone gap and physical distance to the team’s junior members. The text evaluates interactions at one standard deviation of the logged gap, 0.74. Log(x), fixed effects, and standard errors are as in Table 8. ** $p<0.01$, *** $p<0.001$.

Developers choose whether to use the assistant, and those who expect larger gains may use it more. Table 10 instruments AI use with peer AI use in the developer’s department, $DeptShare_{jt}$, and office, $OfficeShare_{jt}$, as Section 5.2 does for teams. For senior members, $JuniorDeptShare_{jt}$ averages $DeptShare_{kt}$ over the team’s junior members k, and the sample keeps the senior members who never use the assistant. The instruments are valid if peer use affects these associations with the time-zone gap only through instrumented use. As for teams, a peer’s use changes a member’s gain with a wider gap only through that member’s use or, for senior members, through junior colleagues’ use. At one standard deviation wider, the instrumented increase in junior members’ submissions is 16.0% larger with $DeptShare_{jt}$ and 24.4% larger with $OfficeShare_{jt}$. Their increase in review requests is 7.3% and 6.3% smaller, respectively. For senior members who never use the assistant, the submission gain is 8.5% larger. A wider physical distance again lowers the instrumented submission gains. These estimates are consistent with H2 and H3.

**Table 10. Instrumented Time-Zone Interactions for Junior and Senior Members**

| Sample | Junior members | | | | Senior non-users |
| --- | --- | --- | --- | --- | --- |
| DV | $\log(Submission_{jt})$ | | $\log(ReviewRequest_{jt})$ | | $\log(Submission_{jt})$ |
| $JuniorAIUse_{jt} \times$ | (1) | (2) | (3) | (4) | (5) |
| $\log(HoursToSenior_j)$ | $0.198^{***}$ | $0.291^{***}$ | $-0.101^{**}$ | $-0.087^{*}$ | |
| | (0.043) | (0.047) | (0.034) | (0.037) | |
| $\log(MilesToSenior_j)$ | $-0.050^{***}$ | $-0.060^{***}$ | −0.009 | −0.012 | |
| | (0.007) | (0.009) | (0.006) | (0.007) | |
| $\log(HoursToJunior_j)$ | | | | | $0.109^{***}$ |
| | | | | | (0.028) |
| $\log(MilesToJunior_j)$ | | | | | $-0.043^{***}$ |
| | | | | | (0.009) |
| $JuniorAIUse_{jt}$ | $1.112^{***}$ | $1.546^{***}$ | $1.247^{***}$ | $1.546^{***}$ | $0.337^{***}$ |
| | (0.042) | (0.063) | (0.035) | (0.048) | (0.055) |
| Instrument | $DeptShare_{jt}$ | $OfficeShare_{jt}$ | $DeptShare_{jt}$ | $OfficeShare_{jt}$ | $JuniorDeptShare_{jt}$ |
| First-stage F | 9,592 | 4,668 | 9,592 | 4,668 | 3,443 |
| No. of observations | 739,772 | 739,772 | 739,772 | 739,772 | 130,169 |
| Developer FE | Yes | Yes | Yes | Yes | Yes |
| Year-month FE | Yes | Yes | Yes | Yes | Yes |

Notes. This table examines whether the time-zone interactions in Tables 8 and 9 hold when peer AI use instruments AI use. $DeptShare_{jt}$ is the share of developers in $j$’s department, outside $j$’s teams, who use AI in month $t$, and $OfficeShare_{jt}$ is the same share in $j$’s office. $JuniorDeptShare_{jt}$ is the mean $DeptShare_{kt}$ over the junior members $k$ of $j$’s teams. All columns use two-stage least squares, with first stages and the first-stage F as in Table 5. Columns (1) and (2) estimate the model of Table 8, column (2), and columns (3) and (4) the model of its column (4). These columns use developer-months with both instruments defined. Column (5) estimates the model of Table 9, column (4), for the 7,657 senior members who never use the assistant, with a defined instrument. The text evaluates interactions at one standard deviation of the logged gap, 0.75 in columns (1) to (4) and 0.74 in column (5). Log(x), fixed effects, and standard errors follow Table 8. * $p<0.05$, ** $p<0.01$, *** $p<0.001$.

## 6.2. Developer Visibility and Output Stability

We also examine whether adoption changes junior developers’ contribution shares and rank. If AI helps developers more when their time-zone gap to senior members is wider, their share of team contributions may rise after adoption. Equation (7) tests this prediction in the developer panel.

$$
\begin{aligned}
Y_{jt} = {} & Adoption_{jt} \times [\beta_1 \log(HoursToSenior_j) + \beta_2 \log(MilesToSenior_j)] \\
& + \beta_3\, Adoption_{jt} + \alpha_j + \delta_t + \varepsilon_{jt}
\end{aligned}
\tag{7}
$$

In Equation (7), $Y_{jt}$ is $ContributionShare_{jt}$, $TopContributor_{jt}$, or $\log(WeeklyVariation_{jt})$ for developer $j$ in month $t$. $Adoption_{jt}$ equals one if month $t$ falls in or after the first month of AI use in developer $j$’s team, whose senior members also define the distances. Developer and year-month fixed effects follow Equation (6) and also account for tenure, which rises one for one with calendar time.

Table 11 shows that after adoption, junior developers with wider time-zone gaps to senior members have larger contribution shares and are more likely to be the team’s top contributor. At one standard deviation wider, the increases are 7.6% and 7.9% of the respective panel means. As in Tables 8 and 9, a wider physical distance to senior members lowers both increases. For developers at the senior members’ location, adoption lowers the contribution share by 6.6% and the chance of being the top contributor by 7.8% of the panel means. The pattern is consistent with a redistribution of recorded activity toward junior members with wider gaps. Among developer-months meeting the activity requirements, weekly contribution variation rises 4.7% after adoption for developers at the senior members’ location and 2.1% less at one standard deviation wider gap.

**Table 11. Estimated Effects of AI Adoption on Developer Visibility and Output Stability**

| DV | $Contribution\ Share_{jt}$ | $Top\ Contributor_{jt}$ | $\log(Weekly\ Variation_{jt})$ |
| --- | --- | --- | --- |
| | (1) | (2) | (3) |
| $Adoption_{jt} \times \log(HoursToSenior_j)$ | $0.696^{***}$ | $0.752^{***}$ | $-0.028^{*}$ |
| | (0.143) | (0.177) | (0.013) |
| $Adoption_{jt} \times \log(MilesToSenior_j)$ | $-0.098^{**}$ | $-0.113^{**}$ | $-0.001$ |
| | (0.034) | (0.041) | (0.003) |
| $Adoption_{jt}$ | $-0.454^{***}$ | $-0.552^{***}$ | $0.046^{***}$ |
| | (0.134) | (0.157) | (0.014) |
| Developer and year-month FE | Yes | Yes | Yes |
| No. of observations | 762,688 | 762,688 | 83,857 |
| Adjusted $R^2$ | 0.412 | 0.282 | 0.429 |

Notes. This table examines effects of AI adoption on junior developers’ contribution share, rank, and weekly output variation. Columns (1) and (2) are in levels, with coefficients and standard errors in percentage points. Column (3) requires three active weeks per developer-month and six active months before adoption, or anywhere in the study period for teams that did not use the assistant during it. The pre-adoption requirement excludes teams adopting before July 2024. The text evaluates interactions at one standard deviation of the logged gap, 0.75, and expresses the share and rank effects relative to their panel means, 6.9% and 7.1%. Log(x), fixed effects, and standard errors are as in Table 8. $^{*}\ p<0.05$, $^{**}\ p<0.01$, $^{***}\ p<0.001$.

## 7. Discussion

Across 7,074 teams, AI adoption is associated with higher releases and contributions. The gains are larger with wider time-zone gaps, particularly between senior and junior members. Within teams, junior members’ AI use coincides with more submissions by juniors and by senior members, including senior nonusers. These patterns are consistent with AI reducing dependence on synchronous access to expertise, but the data do not capture questions, answers, or waiting time.

## 7.1. Theoretical Implications

Research on AI and productivity often examines individual output, but such gains need not carry through to team output. In software development, code must be reviewed, tested, and integrated, so additional contributions can increase colleagues’ workload before they become team output. AI adoption increased team releases by 7%. In months when junior members used AI, they requested more reviews. Taken together, these findings show that teams shipped more software even as juniors sent more work for review. The larger gains in team productivity where time-zone gaps are wider, particularly between junior and senior members, are consistent with AI changing how workers access expertise and allowing gains to extend beyond the individual user.

Research on knowledge hierarchies links junior members’ use to more submissions by senior members, including those who do not use AI. This pattern fits the view that answering questions consumes experts’ time (Emanuel et al., 2026; Perlow, 1999) and suggests a pathway through which AI could indirectly increase output.

For distributed-team research, the findings suggest that AI can help firms coordinate teams across wider time-zone gaps when answers can be drawn from code, tests, and documentation. It can reduce reliance on overlapping work hours for some questions, potentially widening the locations firms can combine in a team. It does not remove the need for shared time for tacit knowledge, complex decisions, mentoring, and review.

## 7.2. Practical Implications

For managers designing distributed teams, the results point to a potential location choice: AI may make it easier to pair junior developers with senior expertise across wider time-zone gaps. This benefit is most plausible where code, tests, documentation, and policies record answers to recurring questions.

Firms could test this approach in a staged rollout, prioritizing teams with larger senior-junior time-zone gaps while tracking releases and operational outcomes the study does not measure, such as defects, rework, and review time. Keeping project documentation current may increase the share of questions that can be answered asynchronously. Evaluating results at the team level, including senior nonusers is important: their submissions also rise in months when junior members use AI.

## 7.3. Limitations and Future Research

Evidence comes from one firm and one assistant, with voluntary adoption. We infer mechanisms from activity and time-zone patterns because the data omit prompts, responses, colleague consultations, and waiting time. The records do not connect contributions through review and release or measure code quality and review duration. Team, role, and location data are a January 2024 snapshot.

Future work can test whether the team-design implications extend across firms and types of work, measure when AI resolves questions that would otherwise wait, and link submissions to releases, defects, and review duration. Randomized or otherwise more exogenous access can help separate AI effects from adoption choices and show whether firms actually change hiring or team composition across time zones.

# 8. Conclusion

Firms spread software teams across time zones to reach talent, but junior developers in these teams often wait for answers from senior colleagues who are offline. We study how an AI coding assistant changes this constraint in 7,074 teams at a global technology firm. Adoption raises releases, and the gains grow with the time-zone gap, especially the gap between junior and senior members. In months when junior members use AI, those farther from senior colleagues in time shift toward work they complete on their own, and senior members, including those who never use the assistant, submit more code. Our findings suggest that AI can reduce dependence on synchronous access to documented expertise and help firms coordinate teams across wider time-zone gaps. AI may thus expand firms’ location choices for junior talent while leaving a continuing need for shared coordination on complex decisions and review.

# Appendix A. Variable Definitions

*Panel A. Team-level variables*

| Variable | Definition |
| --- | --- |
| $Adoption_{it}$ | Indicator equal to one if any developer in team $i$ has used the AI coding assistant by month $t$. |
| $Release_{it}$ | Monthly software releases of team $i$ in month $t$, equal to the firm-exported per-developer release outcome multiplied by monthly headcount. |
| $Contribution_{it}$ | Number of submissions (commits) plus review requests (pull requests) recorded for team $i$ in month $t$. |
| $MembersContributing_{it}$ | Number of team $i$ members with at least one contribution in month $t$ divided by $\max(HeadCount_{it},1)$, bounded to [0,1]. |
| $TimeZoneGap_i$ | Pair-weighted mean time-zone gap in hours among unordered member pairs of team $i$; each gap is the shorter distance around the 24-hour clock between recorded standard UTC offsets. |
| $Distance_i$ | Pair-weighted average great-circle distance in miles among unordered member pairs of team $i$. |
| $Offices_i$ | Number of distinct office locations represented in team $i$. |
| $GapToSeniors_i$ | Mean time-zone gap in hours across team $i$’s member-to-senior pairs, including zero self-pairs. Senior members are all members tied at the highest team job level. |
| $DistanceToSeniors_i$ | Mean great-circle distance in miles across team $i$’s member-to-senior pairs, including zero self-pairs. |
| $MeanHoursToSenior_{it}$ | Mean time-zone gap in hours between team $i$’s active junior developers in month $t$ and the senior members’ mean UTC offset, weighting each active developer equally; zero when no junior developer is active. |
| $MeanTenure_{it}$ | Mean organizational tenure of team $i$’s members on the first day of month $t$, measured in days and set to zero when the members’ average recorded start date falls after that day. |
| $HeadCount_{it}$ | Headcount of team $i$ in month $t$ from the separate administrative series; missing values are filled forward and then backward within team. |
| $JuniorJuniorGap_i$ | Mean time-zone gap in hours among team $i$’s unordered pairs of two junior members; empty categories are coded zero. |
| $JuniorJuniorDistance_i$ | Mean great-circle distance in miles among team $i$’s unordered pairs of two junior members; empty categories are coded zero. |
| $SeniorJuniorGap_i$ | Mean time-zone gap in hours among team $i$’s senior-junior unordered member pairs; empty categories are coded zero. |
| $SeniorJuniorDistance_i$ | Mean great-circle distance in miles among team $i$’s senior-junior unordered member pairs; empty categories are coded zero. |

*Panel B. Developer-level variables*

| Variable | Definition |
| --- | --- |
| $Contribution_{jt}$ | Total submissions (commits) and review requests (pull requests) by developer $j$ in team $i$ in month $t$. |
| $Submission_{jt}$ | Number of commits by developer $j$ in team $i$ in month $t$. |
| $JuniorAIUse_{jt}$ | In the junior panel, indicator equal to one if junior developer $j$ records AI coding assistant activity in month $t$. In the senior panel, indicator equal to one if at least one junior member of senior member $j$’s team records such activity in month $t$. |
| $ContributionShare_{jt}$ | Developer $j$’s contribution count divided by team $i$’s total in month $t$; zero when the team total is zero. |

| Variable | Definition |
| --- | --- |
| $TopContributor_{jt}$ | Indicator equal to one if developer $j$ is the top contributor in team $i$ in month $t$. Only positive contributors rank, and tied developers receive the same minimum rank. |
| $HoursToSenior_j$ | Time-zone gap in hours, the shorter distance around the 24-hour clock, between developer $j$’s UTC offset and the mean offset of team $i$’s senior group. |
| $MilesToSenior_j$ | Great-circle distance in miles from developer $j$ to the mean coordinates of team $i$’s senior group. |
| $HoursToJunior_j$ | Mean time-zone gap in hours, the shorter distance around the 24-hour clock, between senior member $j$’s UTC offset and the offsets of team $i$’s junior members. |
| $MilesToJunior_j$ | Mean great-circle distance in miles from senior member $j$ to team $i$’s junior members. |
| $ReviewRequest_{jt}$ | Number of pull requests by developer $j$ in team $i$ in month $t$, computed as $\max(Contribution_{jt}-Submission_{jt},0)$ in the anonymized developer extract. |
| $WeeklyVariation_{jt}$ | Standard deviation of developer $j$’s contribution totals across calendar weeks w within month $t$. |

# Online Appendix for “From Substitution to Augmentation: How Generative AI Changes Temporal Coordination in Distributed Teams”

**Online Appendix Figure OA1. AI Usage and Development Records**

Panel (a) uses the AI usage records. Its left chart shows the shares of the 7,074 teams that have adopted and of developers using the AI coding assistant, by month from January 2024 to May 2025. A team adopts in its first month with any AI user, and 4,947 teams adopt during the study period. Adoption reached 42% of teams by December 2024. The middle chart shows the share of members using AI by months since the team’s adoption, and the right chart the share of users still using AI by months since their first use. Developer shares use the developers in the exported member files. Panel (b) uses the development records. Its left chart shows the mean numbers of submissions and review requests per team by month, which rise from 17 to 79 and from 5 to 57. The middle chart indexes mean releases per team to January 2024 = 100. The right chart shows how many contributions, submissions plus review requests, each team records in a month.

(a) AI usage records

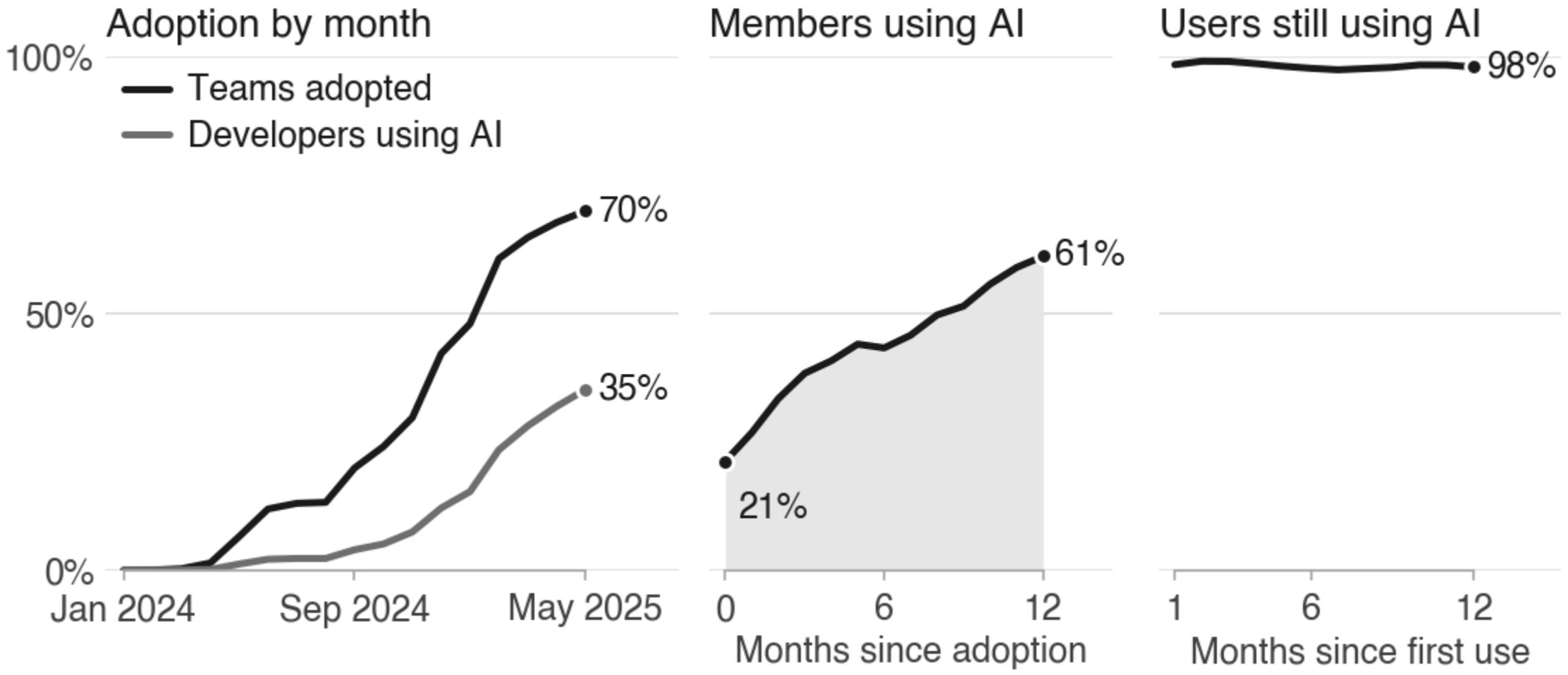

(b) Development records

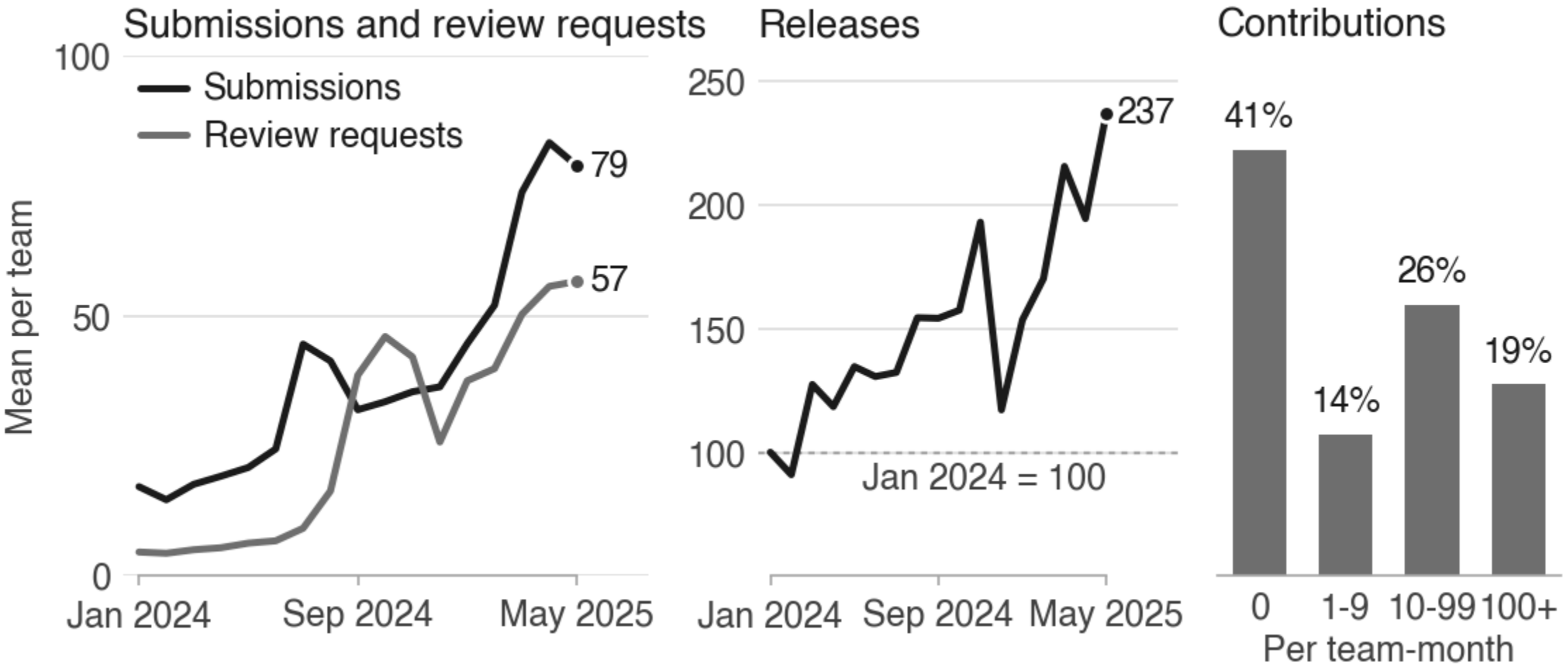

**Online Appendix Figure OA2. Personnel Records and Team Composition**

Panel (a) describes the developers of the 7,074 teams in the exported member files: their standard UTC offsets, team memberships by seniority, and organizational tenure on 1 January 2024, when the median developer had been at the firm 1.8 years. Senior members are all members at the team’s highest level, ties included, so the teams hold 16,914 senior memberships. Keeping one senior member per team, by tenure, would leave 7,074. In panel (b), the left chart shows the shares of senior and junior team memberships by standard UTC offset band. The middle chart shows team headcount. The right chart shows the mean gap between senior and junior members in the 6,071 teams with junior members. Zero hours means that they share a time zone.

(a) Personnel records

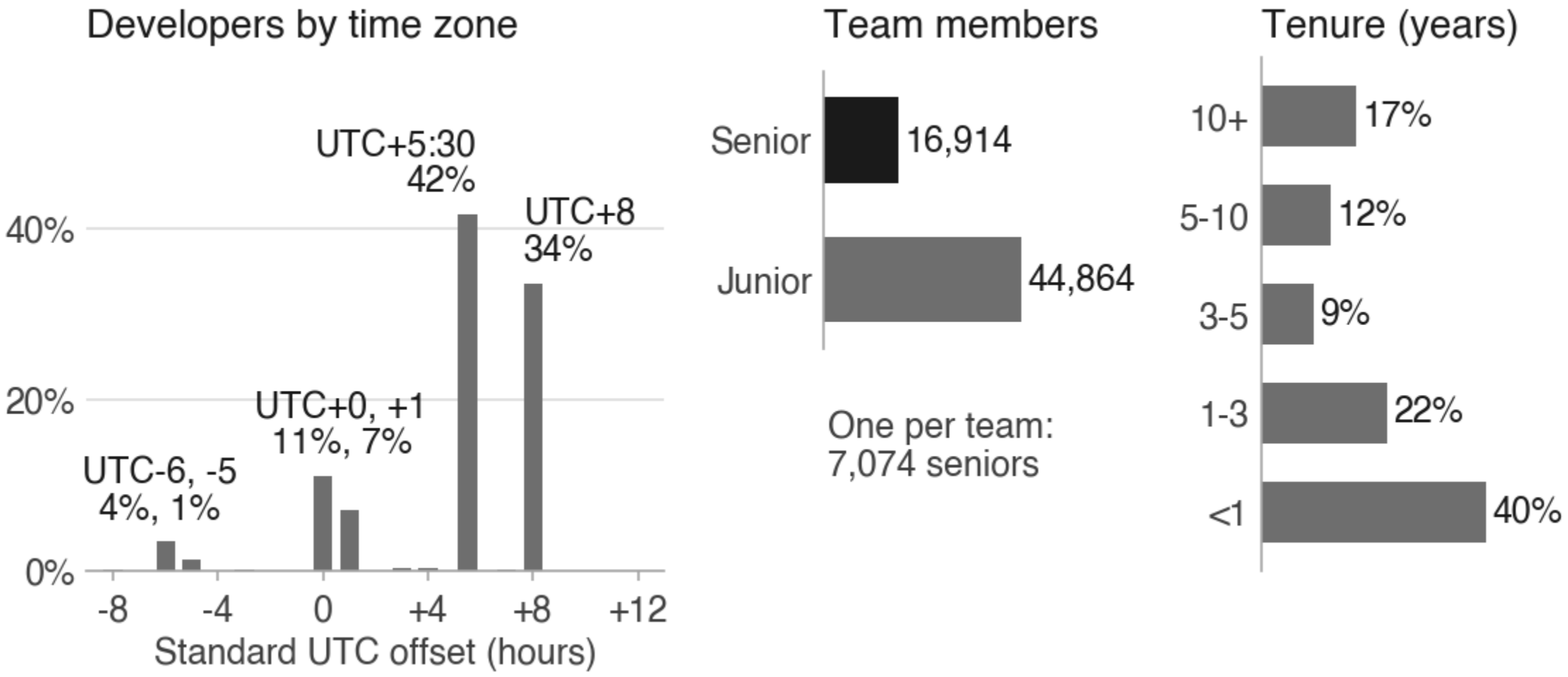

(b) Senior and junior members across time zones

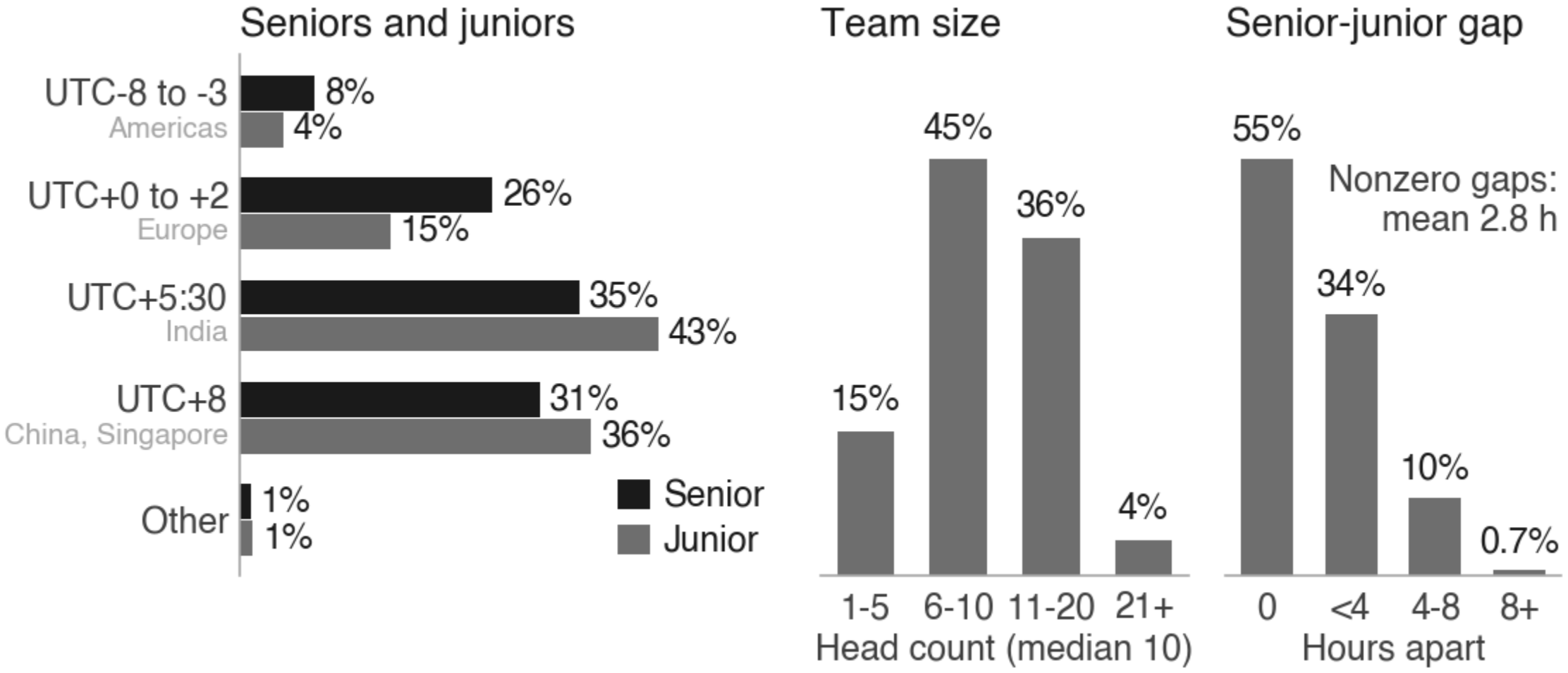

# Online Appendix Figure OA3. Contributions and Participation Before and After AI Adoption

This figure examines contributions and participation, the monthly share of members who contribute, before and after first team use. Month zero is adoption, and negative months precede it. Callaway–Sant’Anna estimates compare each group of teams adopting in the same month with teams that did not use the assistant during the study period and adjust for $\log(MeanTenure_{it})$. They use a varying base period, which compares each pre-adoption month with the month before it. Each series is shown relative to its month −1 estimate. Bars are pointwise 95% confidence intervals from team-clustered standard errors. Each panel shows the full sample of 7,074 teams and the CEM-weighted matched sample of 6,816 teams.

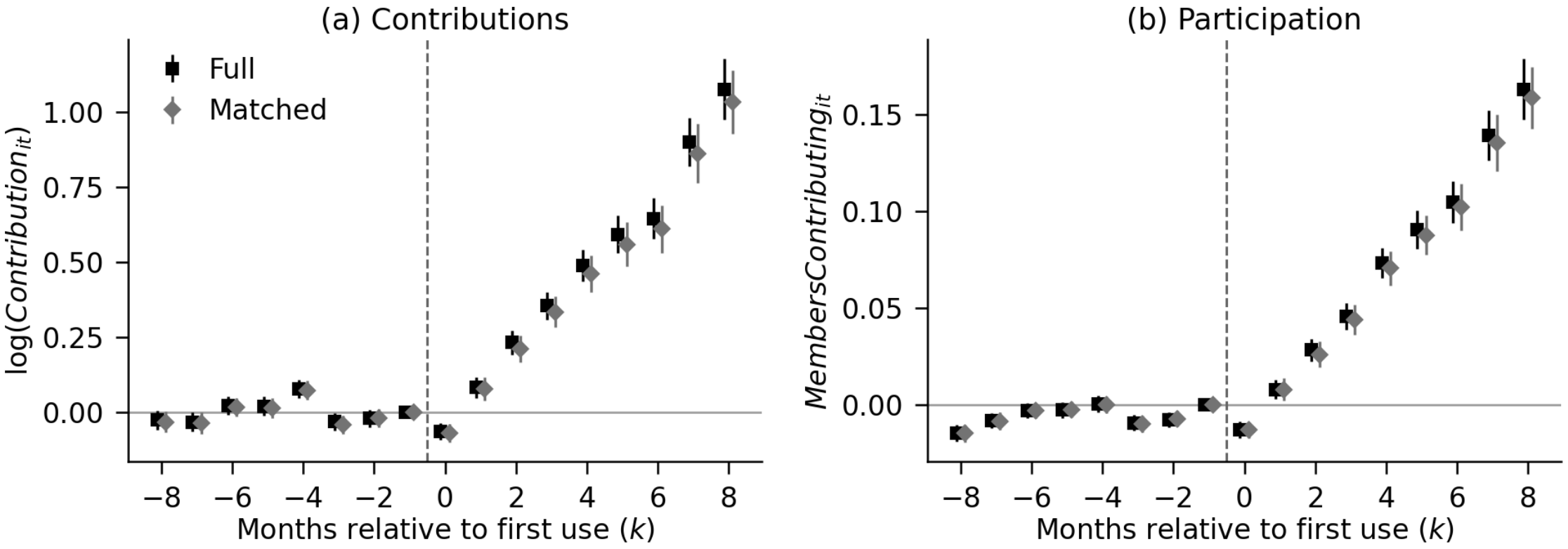

**Online Appendix Figure OA4. Time-Zone Slope of Releases Before and After AI Adoption**

This figure examines whether release trends before adoption differ with the time-zone gap. It plots the coefficients on the event-time indicators of Figure 3 interacted with $\log(TimeZoneGap_i)$, which enter the two-way fixed-effects model of Figure 3 together with those indicators. Event time, controls, fixed effects, samples, and confidence intervals follow Figure 3. The estimates for $k=-8$ to $-2$ are jointly indistinguishable from zero ($p=0.55$ in panel (a) and 0.59 in panel (b)).

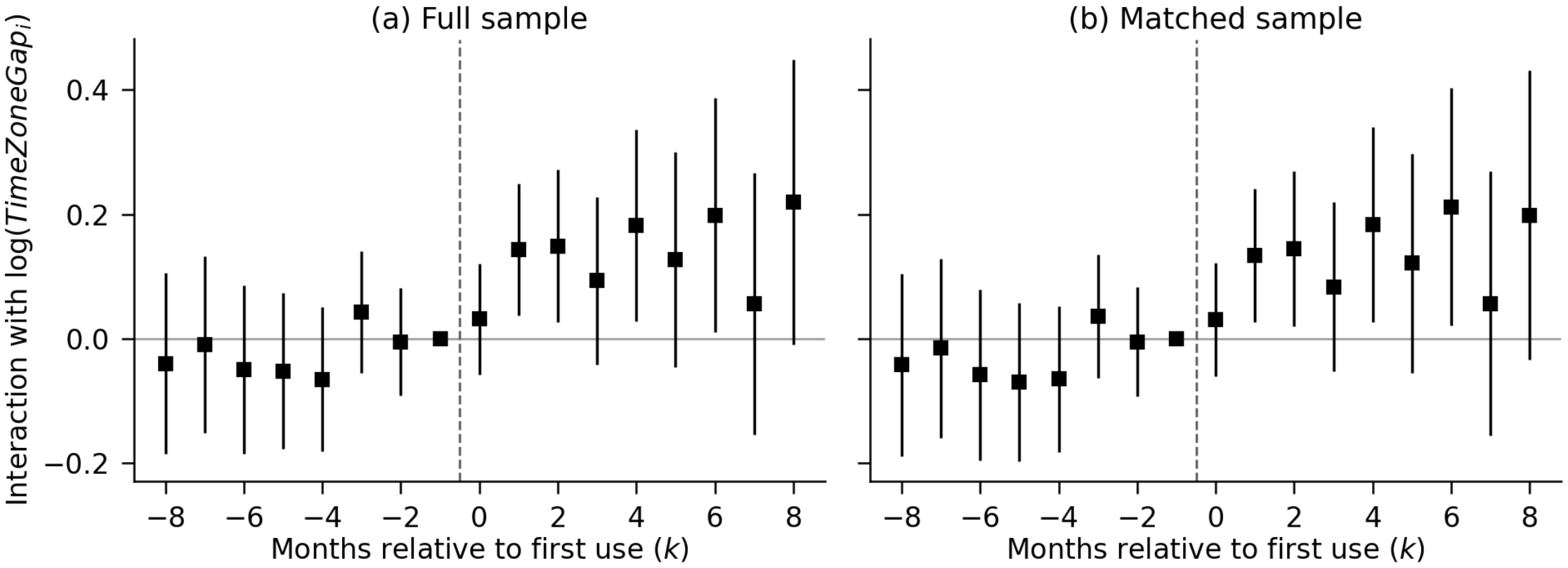

**Online Appendix Table OA1. Team Characteristics Before and After Matching**

This table examines whether adopters and teams that never adopted differ in team characteristics before and after coarsened exact matching. The standardized mean difference (SMD) is the adopters’ mean minus the mean of teams that never adopted, divided by the standard deviation among all 5,024 adopters. SMD before CEM compares 5,024 adopters with 2,050 teams that never adopted. SMD after CEM applies team-level CEM weights to 6,816 matched teams. The matched sample comprises 4,834 eventual adopters and 1,982 teams that never adopted. Matching uses quintiles of the five covariates. The superscript pre marks averages over months before first use, or over the full study period for teams that do not use the assistant during it. After the median replacement of undefined or nonfinite pre-adoption means, matching variables are complete. Weights range from 0.1025 to 11.8904.

| Covariate | SMD before CEM | SMD after CEM |
| --- | ---: | ---: |
| $\log(MeanTenure_i^{\mathrm{pre}})$ | −0.198 | 0.086 |
| $\log(Distance_i)$ | 0.372 | 0.001 |
| $\log(TimeZoneGap_i)$ | 0.064 | −0.015 |
| $\log(Offices_i)$ | 0.297 | −0.011 |
| $\log(Release_i^{\mathrm{pre}})$ | −0.055 | −0.041 |

**Online Appendix Table OA2. Pre-Adoption Predictors of the Month of First AI Adoption**

This table examines predictors of first AI adoption rather than its effects on output. The outcome equals one in the first adoption month and zero in prior months, and teams leave the sample after adoption. Coefficients show how each predictor changes the odds of adopting in a given month, on a log scale. Activity and participation predictors are measured in the previous month. $DistantContributionShare_{i,t-1}$ is the share of the team’s prior-month contributions made by members whose recorded standard UTC offset is at least three hours from the senior members’ mean offset. It is zero when the team records no contributions in that month. Other predictors are logged mean tenure, physical distance, time-zone gap, office count, and headcount. Models include year-month but omit team fixed effects. Sample-size rows report full-sample team-months and first-adoption events. Logged variables use $\ln(1+x)$. Team-clustered standard errors are in parentheses. + $p<0.10$, * $p<0.05$, ** $p<0.01$, *** $p<0.001$.

| DV | (1) First adoption |
| --- | --- |
| $\log(Release_{i,t-1})$ | $0.009^{+}$ |
| | (0.005) |
| $\log(Contribution_{i,t-1})$ | $0.396^{***}$ |
| | (0.014) |
| $DistantContributionShare_{i,t-1}$ | 0.011 |
| | (0.069) |
| $MembersContributing_{i,t-1}$ | $0.475^{***}$ |
| | (0.091) |
| $\log(MeanTenure_{it})$ | $0.057^{***}$ |
| | (0.014) |
| $\log(Distance_{i})$ | $0.059^{***}$ |
| | (0.010) |
| $\log(TimeZoneGap_{i})$ | $-0.119^{**}$ |
| | (0.040) |
| $\log(Offices_{i})$ | −0.066 |
| | (0.082) |
| $\log(HeadCount_{it})$ | $0.072^{*}$ |
| | (0.036) |
| No. of observations | 84,659 |
| No. of adoptions | 4,947 |
| Year-month FE | Yes |

# Online Appendix Table OA3. Characteristics of Adopters and AI Users

This table examines how early and later adopters differed in January 2024 and how members who used the assistant differed from teammates who did not. In Panel A, early adopters first used the assistant before December 2024 (2,100 teams), and later adopters first used it between December 2024 and May 2025 (2,847 teams). The difference subtracts the later adopters’ mean from the early adopters’ mean, and the p-value is from a two-sided Welch t-test of that difference. Panel B covers the 46,545 memberships in the 4,947 adopting teams. A member is a user if the developer used the assistant in any month through May 2025. $Senior_j$ equals one if member $j$ is at the team’s highest job level, and $Tenure_j$ is years at the firm on 1 January 2024. The difference compares users with non-users of the same team using team fixed effects, and its p-value uses team-clustered standard errors. Because it compares members of the same team, this difference can differ from the gap between the two means. For example, users work in teams with smaller gaps, so their mean $\log(HoursToSenior_j)$ is lower, but within teams the two groups have similar gaps. Other variables are defined in Appendix A. $Log(x)=\ln(1+x)$.

| Variable | Early adopters | Later adopters | Difference | p-value |
|---|---|---|---|---|
| Panel A. Early and later adopters, January 2024 | | | | |
| $\log(Release_{it})$ | 3.109 | 2.486 | 0.623 | <0.001 |
| $\log(Contribution_{it})$ | 2.392 | 1.378 | 1.014 | <0.001 |
| $MembersContributing_{it}$ | 0.255 | 0.145 | 0.110 | <0.001 |
| $\log(TimeZoneGap_i)$ | 0.484 | 0.465 | 0.019 | 0.290 |
| $\log(Distance_i)$ | 5.037 | 4.993 | 0.044 | 0.605 |
| $\log(Offices_i)$ | 1.188 | 1.180 | 0.008 | 0.420 |
| $\log(MeanTenure_{it})$ | 6.881 | 6.751 | 0.130 | 0.006 |
| $\log(HeadCount_{it})$ | 2.333 | 2.318 | 0.015 | 0.227 |
| Panel B. Users and non-users within adopting teams, by May 2025 | | | | |
| Variable | Users | Non-users | Difference | p-value |
| $Senior_j$ | 0.234 | 0.254 | −0.038 | <0.001 |
| $\log(Tenure_j)$ | 1.193 | 1.184 | 0.006 | 0.563 |
| $\log(HoursToSenior_j)$ | 0.362 | 0.495 | 0.008 | 0.233 |

**Online Appendix Table OA4. Estimated Effects of AI Adoption on Team Submissions and Review Requests**

This table examines how AI adoption changes team submissions and review requests and how these effects vary with the time-zone gap and physical distance. Columns (1) and (2) model $\log(Submission_{it})$, team $i$’s code submissions in month $t$, columns (3) and (4) model $\log(ReviewRequest_{it})$, its contributions minus its submissions, and column (5) models review requests per release, $\ln(1+ReviewRequest_{it}) - \ln(1+Release_{it})$. Columns (1) and (3) include $Adoption_{it}$. Columns (2), (4), and (5) add its interactions with $\log(TimeZoneGap_i)$, $\log(Distance_i)$, and $\log(Offices_i)$, as in Table 4. All models use the full sample, and matched-sample estimates are similar. Log(x), controls, fixed effects, and standard errors follow Table 3. $^{*}$ $p<0.05$, $^{***}$ $p<0.001$.

| DV | $\log(Submission_{it})$ | | $\log(ReviewRequest_{it})$ | | $\log(ReviewRequest_{it}/Release_{it})$ |
| --- | --- | --- | --- | --- | --- |
| | (1) | (2) | (3) | (4) | (5) |
| $Adoption_{it} \times \log(TimeZoneGap_i)$ | | $0.304^{***}$ | | $-0.274^{***}$ | $-0.414^{***}$ |
| | | (0.041) | | (0.038) | (0.090) |
| $Adoption_{it} \times \log(Distance_i)$ | | −0.012 | | 0.006 | 0.029 |
| | | (0.012) | | (0.011) | (0.024) |
| $Adoption_{it} \times \log(Offices_i)$ | | $-0.523^{***}$ | | 0.045 | −0.219 |
| | | (0.093) | | (0.086) | (0.201) |
| $Adoption_{it}$ | $0.509^{***}$ | $1.044^{***}$ | $0.738^{***}$ | $0.783^{***}$ | $0.981^{***}$ |
| | (0.019) | (0.078) | (0.017) | (0.072) | (0.162) |
| $\log(MeanTenure_{it})$ | $0.152^{***}$ | $0.149^{***}$ | $0.154^{***}$ | $0.151^{***}$ | $-0.069^{*}$ |
| | (0.017) | (0.017) | (0.017) | (0.017) | (0.031) |
| $\log(HeadCount_{it})$ | $0.222^{***}$ | $0.228^{***}$ | $0.140^{***}$ | $0.149^{***}$ | $-0.983^{***}$ |
| | (0.039) | (0.039) | (0.036) | (0.036) | (0.108) |
| No. of observations | 120,258 | 120,258 | 120,258 | 120,258 | 120,258 |
| Team and year-month FE | Yes | Yes | Yes | Yes | Yes |

**Online Appendix Table OA5. Extreme-Value Checks for Release Effects of AI Adoption**

This table examines whether extreme release records drive the effects of AI adoption on releases. All columns model $\log(Release_{it})$ in the full sample of January 2024–May 2025 team-months. The three columns cap values at the 99th percentile, drop observations above the 99.9th percentile, or remove the highest-volume team. Panel A reports the average adoption effect, as in Table 3, column (1). Panel B reports how the adoption effect varies with the time-zone gap in models that also include the physical-distance and office-count interactions, as in Table 4, column (1). Log(x), controls, fixed effects, and standard errors follow these tables. $^{+}$ $p<0.10$, $^{***}$ $p<0.001$.

| DV | | $\log(Release_{it})$ | |
| --- | --- | --- | --- |
| | (1) Winsorized at 99th percentile | (2) Trimmed above 99.9th percentile | (3) Maximum team removed |
| Panel A. Average adoption effect | | | |
| $Adoption_{it}$ | $0.066^{+}$ | $0.065^{+}$ | $0.065^{+}$ |
| | (0.038) | (0.038) | (0.038) |
| $\log(MeanTenure_{it})$ | $0.217^{***}$ | $0.218^{***}$ | $0.217^{***}$ |
| | (0.028) | (0.028) | (0.028) |
| $\log(HeadCount_{it})$ | $1.133^{***}$ | $1.142^{***}$ | $1.142^{***}$ |
| | (0.105) | (0.105) | (0.105) |
| Panel B. Time-zone moderation | | | |
| $Adoption_{it} \times \log(TimeZoneGap_{i})$ | $0.137^{+}$ | $0.141^{+}$ | $0.142^{+}$ |
| | (0.078) | (0.078) | (0.078) |
| $Adoption_{it} \times \log(Distance_{i})$ | −0.022 | −0.023 | −0.022 |
| | (0.021) | (0.021) | (0.021) |
| $Adoption_{it} \times \log(Offices_{i})$ | 0.261 | 0.265 | 0.261 |
| | (0.175) | (0.175) | (0.175) |
| $Adoption_{it}$ | −0.195 | −0.198 | −0.198 |
| | (0.141) | (0.141) | (0.141) |
| $\log(MeanTenure_{it})$ | $0.220^{***}$ | $0.221^{***}$ | $0.221^{***}$ |
| | (0.028) | (0.028) | (0.028) |
| $\log(HeadCount_{it})$ | $1.123^{***}$ | $1.133^{***}$ | $1.132^{***}$ |
| | (0.105) | (0.105) | (0.105) |
| No. of observations | 120,258 | 120,137 | 120,241 |
| No. of teams | 7,074 | 7,074 | 7,073 |
| Team and year-month FE | Yes | Yes | Yes |

**Online Appendix Table OA6. AI Adoption Effects Net of Organizational Boundaries**

This table examines how the effects of AI adoption on output vary with the time-zone gap net of organizational boundaries. Columns, samples, weights, controls, fixed effects, and standard errors follow Table 4. $SpansDepartments_i$, $SpansCompanies_{it}$, and $SpansLanguages_i$ equal one if team $i$ spans departments, vendor and client staff, or English- and non-English-speaking countries. $SpansCompanies_{it}$ can change by month as vendor staff join or leave the team. Their interactions with $Adoption_{it}$ enter jointly with the time-zone, distance, and office-count interactions in Equation (3). $Log(x)=ln(1+x)$. $^{*}$ $p<0.05$, $^{**}$ $p<0.01$, $^{***}$ $p<0.001$.

| DV | $\log(Release_{it})$ | | $\log(Contribution_{it})$ | |
|---|---|---|---|---|
| Sample | Full | CEM | Full | CEM |
| | (1) | (2) | (3) | (4) |
| $Adoption_{it} \times \log(TimeZoneGap_i)$ | $0.229^{**}$ | $0.215^{**}$ | $0.244^{***}$ | $0.274^{***}$ |
| | (0.081) | (0.082) | (0.041) | (0.042) |
| $Adoption_{it} \times SpansLanguages_i$ | $-0.301^{***}$ | $-0.237^{*}$ | $0.123^{*}$ | $0.100^{*}$ |
| | (0.091) | (0.094) | (0.048) | (0.050) |
| $Adoption_{it} \times SpansDepartments_i$ | −0.054 | −0.057 | $-0.094^{*}$ | $-0.095^{*}$ |
| | (0.093) | (0.094) | (0.047) | (0.048) |
| $Adoption_{it} \times SpansCompanies_{it}$ | $0.252^{***}$ | $0.228^{**}$ | $0.094^{*}$ | $0.092^{*}$ |
| | (0.073) | (0.073) | (0.039) | (0.040) |
| $Adoption_{it} \times \log(Distance_i)$ | −0.030 | −0.031 | −0.007 | −0.007 |
| | (0.022) | (0.023) | (0.012) | (0.012) |
| $Adoption_{it} \times \log(Offices_i)$ | $0.494^{**}$ | $0.460^{*}$ | $-0.619^{***}$ | $-0.658^{***}$ |
| | (0.185) | (0.193) | (0.100) | (0.104) |
| $Adoption_{it}$ | $-0.510^{***}$ | $-0.454^{**}$ | $1.256^{***}$ | $1.260^{***}$ |
| | (0.154) | (0.160) | (0.083) | (0.087) |
| $SpansCompanies_{it}$ | $0.240^{*}$ | $0.309^{*}$ | −0.033 | −0.043 |
| | (0.118) | (0.122) | (0.055) | (0.057) |
| $\log(MeanTenure_{it})$ | $0.219^{***}$ | $0.184^{***}$ | $0.185^{***}$ | $0.173^{***}$ |
| | (0.028) | (0.029) | (0.019) | (0.023) |
| $\log(HeadCount_{it})$ | $1.039^{***}$ | $1.030^{***}$ | $0.245^{***}$ | $0.224^{***}$ |
| | (0.112) | (0.115) | (0.040) | (0.046) |
| No. of teams | 7,074 | 6,816 | 7,074 | 6,816 |
| No. of observations | 120,258 | 115,872 | 120,258 | 115,872 |
| Adjusted $R^2$ | 0.633 | 0.654 | 0.793 | 0.786 |
| Team and year-month FE | Yes | Yes | Yes | Yes |

**Online Appendix Table OA7. AI Adoption Effects by Daylight-Saving Period and Holidays**

This table examines how AI adoption effects change with the daylight-saving period in Panel A and with public holidays in Panel B. Columns (1) and (2) model $\log(Release_{it})$, columns (3) and (4) $\log(Contribution_{it})$, and columns (5) and (6) $MembersContributing_{it}$. Log(x), weights, and standard errors follow Table 4. $DaylightSaving_t$ equals one in March through October. Panel A lets the adoption effect and its slope in $\log(GapToSeniors_i)$ differ between these months and the rest of the year, and $\log(GapToSeniors_i) \times DaylightSaving_t$ absorbs seasonal differences between teams with wider and narrower gaps. The time-zone slope of the adoption effect is the sum of the first two coefficients from March through October and the second coefficient otherwise. Models also include the controls of Table 3 and team and year-month fixed effects. Panel B replaces the daylight-saving terms with $\log(UnsharedHolidays_{it})$ and its interaction with $Adoption_{it}$. $UnsharedHolidays_{it}$ is team $i$’s mean number of public-holiday days in month $t$, excluding days that are holidays in every member’s country. One holiday day instead of none raises $\log(UnsharedHolidays_{it})$ by 0.69. A model that interacts every Panel A term with an indicator for the 2,092 teams whose gap to senior members changes with the clocks estimates the triple interaction separately for these teams. These teams differ from the 4,982 teams with fixed gaps by −0.439* (0.185) for releases, 0.008 (0.088) for contributions, and −0.018 (0.013) for participation in the full sample and by −0.296 (0.195) for releases in the CEM sample. + p<0.10, * p<0.05, ** p<0.01, *** p<0.001.

| DV | $\log(Release_{it})$ | | $\log(Contribution_{it})$ | | $MembersContributing_{it}$ | |
|---|---|---|---|---|---|---|
| Sample | Full | CEM | Full | CEM | Full | CEM |
| | (1) | (2) | (3) | (4) | (5) | (6) |
| Panel A. Daylight-saving period | | | | | | |
| $Adoption_{it} \times \log(GapToSeniors_i) \times DaylightSaving_t$ | $-0.142^{**}$ | $-0.124^{*}$ | $-0.086^{***}$ | $-0.080^{**}$ | $-0.010^{**}$ | $-0.010^{**}$ |
| | (0.053) | (0.054) | (0.024) | (0.025) | (0.004) | (0.004) |
| $Adoption_{it} \times \log(GapToSeniors_i)$ | $0.256^{**}$ | $0.247^{**}$ | $0.298^{***}$ | $0.319^{***}$ | $0.046^{***}$ | $0.050^{***}$ |
| | (0.078) | (0.080) | (0.040) | (0.041) | (0.006) | (0.007) |
| $Adoption_{it} \times \log(DistanceToSeniors_i)$ | −0.026 | −0.028 | −0.018 | −0.017 | −0.003 | $-0.003^{+}$ |
| | (0.021) | (0.022) | (0.011) | (0.012) | (0.002) | (0.002) |
| $Adoption_{it} \times \log(Offices_i)$ | 0.261 | 0.264 | $-0.493^{***}$ | $-0.545^{***}$ | $-0.092^{***}$ | $-0.093^{***}$ |
| | (0.170) | (0.175) | (0.088) | (0.090) | (0.013) | (0.014) |
| $Adoption_{it} \times DaylightSaving_t$ | $0.188^{***}$ | $0.109^{*}$ | $0.148^{***}$ | $0.126^{***}$ | $0.011^{**}$ | $0.010^{**}$ |
| | (0.047) | (0.054) | (0.022) | (0.025) | (0.003) | (0.004) |
| $\log(GapToSeniors_i) \times DaylightSaving_t$ | $0.066^{*}$ | $0.048^{+}$ | −0.017 | $-0.025^{+}$ | $-0.003^{+}$ | $-0.003^{+}$ |
| | (0.026) | (0.027) | (0.012) | (0.013) | (0.002) | (0.002) |
| $Adoption_{it}$ | $-0.302^{*}$ | $-0.243^{+}$ | $1.124^{***}$ | $1.148^{***}$ | $0.194^{***}$ | $0.193^{***}$ |
| | (0.139) | (0.143) | (0.074) | (0.077) | (0.012) | (0.012) |
| $\log(MeanTenure_{it})$ | $0.220^{***}$ | $0.186^{***}$ | $0.184^{***}$ | $0.172^{***}$ | $0.025^{***}$ | $0.023^{***}$ |
| | (0.028) | (0.029) | (0.019) | (0.023) | (0.003) | (0.003) |
| $\log(HeadCount_{it})$ | $1.131^{***}$ | $1.147^{***}$ | $0.241^{***}$ | $0.215^{***}$ | $-0.148^{***}$ | $-0.166^{***}$ |
| | (0.105) | (0.108) | (0.038) | (0.044) | (0.008) | (0.009) |
| Panel B. Public holidays | | | | | | |
| $Adoption_{it} \times \log(UnsharedHolidays_{it})$ | $0.140^{*}$ | 0.096 | $0.107^{***}$ | $0.101^{***}$ | $0.020^{***}$ | $0.019^{***}$ |
| | (0.058) | (0.059) | (0.028) | (0.029) | (0.004) | (0.004) |
| $Adoption_{it} \times \log(GapToSeniors_i)$ | $0.130^{+}$ | $0.143^{+}$ | $0.220^{***}$ | $0.246^{***}$ | $0.035^{***}$ | $0.039^{***}$ |
| | (0.076) | (0.077) | (0.038) | (0.040) | (0.006) | (0.006) |
| $Adoption_{it} \times \log(DistanceToSeniors_i)$ | −0.030 | −0.030 | $-0.020^{+}$ | $-0.020^{+}$ | $-0.003^{+}$ | $-0.004^{*}$ |
| | (0.021) | (0.022) | (0.011) | (0.012) | (0.002) | (0.002) |

| DV | $\log(Release_{it})$ | | $\log(Contribution_{it})$ | | $MembersContributing_{it}$ | |
|---|---|---|---|---|---|---|
| Sample | Full | CEM | Full | CEM | Full | CEM |
| | (1) | (2) | (3) | (4) | (5) | (6) |
| $Adoption_{it} \times \log(Offices_i)$ | 0.221 | 0.235 | $-0.526^{***}$ | $-0.577^{***}$ | $-0.098^{***}$ | $-0.099^{***}$ |
| | (0.171) | (0.177) | (0.088) | (0.091) | (0.013) | (0.014) |
| $\log(UnsharedHolidays_{it})$ | $-0.085^{***}$ | $-0.056^{*}$ | $-0.085^{***}$ | $-0.083^{***}$ | $-0.009^{***}$ | $-0.008^{***}$ |
| | (0.024) | (0.028) | (0.012) | (0.013) | (0.002) | (0.002) |
| $Adoption_{it}$ | −0.158 | −0.154 | $1.235^{***}$ | $1.246^{***}$ | $0.205^{***}$ | $0.203^{***}$ |
| | (0.138) | (0.143) | (0.074) | (0.077) | (0.012) | (0.012) |
| $\log(MeanTenure_{it})$ | $0.221^{***}$ | $0.186^{***}$ | $0.185^{***}$ | $0.173^{***}$ | $0.025^{***}$ | $0.023^{***}$ |
| | (0.028) | (0.029) | (0.019) | (0.023) | (0.003) | (0.003) |
| $\log(HeadCount_{it})$ | $1.129^{***}$ | $1.147^{***}$ | $0.240^{***}$ | $0.215^{***}$ | $-0.149^{***}$ | $-0.166^{***}$ |
| | (0.105) | (0.108) | (0.038) | (0.044) | (0.008) | (0.009) |
| No. of teams | 7,074 | 6,816 | 7,074 | 6,816 | 7,074 | 6,816 |
| No. of observations | 120,258 | 115,872 | 120,258 | 115,872 | 120,258 | 115,872 |
| Team and year-month FE | Yes | Yes | Yes | Yes | Yes | Yes |

**Online Appendix Table OA8. Estimated AI Adoption Effects by Team-Specific Clock Changes**

This table examines how AI adoption effects change when daylight saving time widens or narrows a team’s gap to senior members. Panels A and B interact adoption with $DSTGapChange_{it}$, team $i$’s exact gap to senior members in month $t$ minus its fixed gap on standard time, in hours. Positive values indicate widening. The monthly gap averages daily gaps to senior members, calculated from office coordinates and the Internet Assigned Numbers Authority time-zone database, which records local clock-change rules. Each daily gap is the shorter distance around the 24-hour clock between local UTC offsets. Panels C and D jointly include narrowing, $N_{it}=\max(-DSTGapChange_{it},0)$, and widening, $W_{it}=\max(DSTGapChange_{it},0)$, and their adoption interactions. Panels A and C use all analysis teams, and Panels B and D use only teams with changing gaps to assess whether teams with constant gaps drive the comparison. Columns, samples, weights, and standard errors follow Table OA7. Models also include team and year-month fixed effects. + p<0.10, * p<0.05, ** p<0.01, *** p<0.001.

| DV | $\log(Release_{it})$ | | $\log(Contribution_{it})$ | | $MembersContributing_{it}$ | |
|---|---|---|---|---|---|---|
| Sample | Full | CEM | Full | CEM | Full | CEM |
| | (1) | (2) | (3) | (4) | (5) | (6) |
| Panel A. Gap changes in all analysis teams | | | | | | |
| $Adoption_{it} \times DSTGapChange_{it}$ | $0.327^{*}$ | $0.350^{*}$ | $0.239^{**}$ | $0.192^{*}$ | $0.061^{***}$ | $0.053^{***}$ |
| | (0.160) | (0.165) | (0.080) | (0.082) | (0.013) | (0.013) |
| $Adoption_{it} \times \log(GapToSeniors_{i})$ | $0.215^{**}$ | $0.217^{**}$ | $0.279^{***}$ | $0.297^{***}$ | $0.049^{***}$ | $0.052^{***}$ |
| | (0.078) | (0.080) | (0.039) | (0.041) | (0.006) | (0.007) |
| $Adoption_{it} \times \log(DistanceToSeniors_{i})$ | −0.027 | −0.028 | −0.018 | −0.018 | −0.003 | $-0.003^{+}$ |
| | (0.021) | (0.022) | (0.011) | (0.012) | (0.002) | (0.002) |
| $Adoption_{it} \times \log(Offices_{i})$ | 0.250 | 0.252 | $-0.501^{***}$ | $-0.552^{***}$ | $-0.094^{***}$ | $-0.095^{***}$ |
| | (0.170) | (0.176) | (0.088) | (0.090) | (0.013) | (0.014) |
| $DSTGapChange_{it}$ | −0.108 | 0.003 | 0.035 | $0.078^{+}$ | −0.004 | 0.001 |
| | (0.080) | (0.083) | (0.040) | (0.040) | (0.006) | (0.006) |
| $Adoption_{it}$ | −0.180 | −0.166 | $1.218^{***}$ | $1.229^{***}$ | $0.203^{***}$ | $0.200^{***}$ |
| | (0.138) | (0.142) | (0.074) | (0.076) | (0.012) | (0.012) |
| $\log(MeanTenure_{it})$ | $0.221^{***}$ | $0.186^{***}$ | $0.184^{***}$ | $0.172^{***}$ | $0.025^{***}$ | $0.023^{***}$ |
| | (0.028) | (0.029) | (0.019) | (0.023) | (0.003) | (0.003) |
| $\log(HeadCount_{it})$ | $1.132^{***}$ | $1.149^{***}$ | $0.242^{***}$ | $0.216^{***}$ | $-0.148^{***}$ | $-0.166^{***}$ |
| | (0.105) | (0.108) | (0.038) | (0.044) | (0.008) | (0.009) |
| No. of observations | 120,258 | 115,872 | 120,258 | 115,872 | 120,258 | 115,872 |
| No. of teams | 7,074 | 6,816 | 7,074 | 6,816 | 7,074 | 6,816 |
| Panel B. Gap changes in teams with changing gaps | | | | | | |
| $Adoption_{it} \times DSTGapChange_{it}$ | $0.316^{+}$ | $0.359^{+}$ | $0.350^{***}$ | $0.293^{**}$ | $0.072^{***}$ | $0.064^{***}$ |
| | (0.174) | (0.183) | (0.088) | (0.091) | (0.014) | (0.015) |
| $Adoption_{it} \times \log(GapToSeniors_{i})$ | 0.000 | 0.508 | $0.401^{+}$ | $0.580^{*}$ | 0.043 | 0.058 |
| | (0.395) | (0.396) | (0.210) | (0.241) | (0.036) | (0.043) |
| $Adoption_{it} \times \log(DistanceToSeniors_{i})$ | 0.013 | −0.358 | −0.247 | $-0.361^{*}$ | −0.024 | −0.033 |
| | (0.287) | (0.290) | (0.154) | (0.174) | (0.027) | (0.031) |
| $Adoption_{it} \times \log(Offices_{i})$ | 0.280 | 0.331 | $-0.573^{***}$ | $-0.584^{***}$ | $-0.100^{***}$ | $-0.094^{***}$ |
| | (0.214) | (0.219) | (0.115) | (0.119) | (0.017) | (0.018) |
| $DSTGapChange_{it}$ | −0.071 | 0.095 | $-0.167^{***}$ | $-0.128^{*}$ | $-0.032^{***}$ | $-0.026^{***}$ |
| | (0.104) | (0.114) | (0.051) | (0.053) | (0.007) | (0.008) |
| $Adoption_{it}$ | −0.331 | 1.803 | $2.934^{**}$ | $3.601^{***}$ | $0.381^{*}$ | $0.417^{*}$ |
| | (1.694) | (1.720) | (0.915) | (1.020) | (0.156) | (0.177) |
| $\log(MeanTenure_{it})$ | $0.291^{***}$ | $0.281^{***}$ | $0.151^{***}$ | $0.161^{**}$ | $0.026^{***}$ | $0.026^{***}$ |
| | (0.065) | (0.075) | (0.041) | (0.056) | (0.006) | (0.005) |
| $\log(HeadCount_{it})$ | $1.069^{***}$ | $1.022^{***}$ | $0.245^{**}$ | $0.203^{*}$ | $-0.194^{***}$ | $-0.196^{***}$ |
| | (0.187) | (0.195) | (0.079) | (0.084) | (0.015) | (0.017) |
| No. of observations | 35,564 | 33,626 | 35,564 | 33,626 | 35,564 | 33,626 |
| No. of teams | 2,092 | 1,978 | 2,092 | 1,978 | 2,092 | 1,978 |

| DV | $\log(Release_{it})$ | | $\log(Contribution_{it})$ | | $MembersContributing_{it}$ | |
|---|---|---|---|---|---|---|
| Sample | Full | CEM | Full | CEM | Full | CEM |
| | (1) | (2) | (3) | (4) | (5) | (6) |
| Panel C. Gap narrowing in all analysis teams | | | | | | |
| $Adoption_{it} \times N_{it}$ | −0.163 | −0.264 | $−0.220^{**}$ | $−0.197^{*}$ | $−0.061^{***}$ | $−0.056^{***}$ |
| | (0.158) | (0.163) | (0.079) | (0.081) | (0.012) | (0.012) |
| $Adoption_{it} \times W_{it}$ | $1.730^{**}$ | $1.292^{+}$ | 0.260 | 0.037 | 0.038 | 0.009 |
| | (0.620) | (0.700) | (0.333) | (0.361) | (0.058) | (0.063) |
| $Adoption_{it} \times \log(GapToSeniors_{i})$ | $0.184^{*}$ | $0.200^{*}$ | $0.274^{***}$ | $0.297^{***}$ | $0.049^{***}$ | $0.052^{***}$ |
| | (0.078) | (0.079) | (0.039) | (0.041) | (0.006) | (0.006) |
| $Adoption_{it} \times \log(DistanceToSeniors_{i})$ | −0.029 | −0.029 | −0.019 | −0.018 | −0.003 | $−0.003^{+}$ |
| | (0.021) | (0.022) | (0.011) | (0.012) | (0.002) | (0.002) |
| $Adoption_{it} \times \log(Offices_{i})$ | 0.272 | 0.263 | $−0.499^{***}$ | $−0.552^{***}$ | $−0.095^{***}$ | $−0.096^{***}$ |
| | (0.170) | (0.176) | (0.088) | (0.090) | (0.013) | (0.014) |
| $N_{it}$ | 0.046 | −0.004 | $−0.095^{*}$ | $−0.119^{**}$ | −0.003 | −0.005 |
| | (0.081) | (0.084) | (0.041) | (0.041) | (0.006) | (0.006) |
| $W_{it}$ | −0.484 | 0.090 | $−0.450^{***}$ | $−0.396^{**}$ | $−0.065^{**}$ | $−0.053^{*}$ |
| | (0.322) | (0.375) | (0.135) | (0.153) | (0.020) | (0.022) |
| $Adoption_{it}$ | −0.193 | −0.173 | $1.218^{***}$ | $1.230^{***}$ | $0.203^{***}$ | $0.200^{***}$ |
| | (0.138) | (0.142) | (0.074) | (0.076) | (0.012) | (0.012) |
| $\log(MeanTenure_{it})$ | $0.221^{***}$ | $0.186^{***}$ | $0.184^{***}$ | $0.172^{***}$ | $0.025^{***}$ | $0.023^{***}$ |
| | (0.028) | (0.029) | (0.019) | (0.023) | (0.003) | (0.003) |
| $\log(HeadCount_{it})$ | $1.131^{***}$ | $1.148^{***}$ | $0.241^{***}$ | $0.216^{***}$ | $−0.148^{***}$ | $−0.166^{***}$ |
| | (0.105) | (0.108) | (0.038) | (0.044) | (0.008) | (0.009) |
| No. of observations | 120,258 | 115,872 | 120,258 | 115,872 | 120,258 | 115,872 |
| No. of teams | 7,074 | 6,816 | 7,074 | 6,816 | 7,074 | 6,816 |
| Panel D. Gap narrowing in teams with changing gaps | | | | | | |
| $Adoption_{it} \times N_{it}$ | −0.100 | −0.215 | $−0.377^{***}$ | $−0.328^{***}$ | $−0.081^{***}$ | $−0.073^{***}$ |
| | (0.169) | (0.180) | (0.090) | (0.091) | (0.014) | (0.014) |
| $Adoption_{it} \times W_{it}$ | $1.762^{**}$ | $1.522^{*}$ | 0.135 | −0.002 | 0.008 | −0.007 |
| | (0.630) | (0.717) | (0.319) | (0.351) | (0.053) | (0.060) |
| $Adoption_{it} \times \log(GapToSeniors_{i})$ | 0.135 | 0.585 | $0.382^{+}$ | $0.562^{*}$ | 0.037 | 0.054 |
| | (0.400) | (0.403) | (0.210) | (0.241) | (0.037) | (0.043) |
| $Adoption_{it} \times \log(DistanceToSeniors_{i})$ | −0.122 | −0.439 | −0.229 | $−0.343^{*}$ | −0.018 | −0.028 |
| | (0.291) | (0.297) | (0.155) | (0.174) | (0.027) | (0.031) |
| $Adoption_{it} \times \log(Offices_{i})$ | 0.339 | $0.369^{+}$ | $−0.580^{***}$ | $−0.593^{***}$ | $−0.103^{***}$ | $−0.096^{***}$ |
| | (0.214) | (0.219) | (0.116) | (0.119) | (0.017) | (0.018) |
| $N_{it}$ | −0.073 | −0.117 | $0.137^{*}$ | 0.103 | $0.030^{***}$ | $0.026^{**}$ |
| | (0.119) | (0.130) | (0.063) | (0.064) | (0.009) | (0.009) |
| $W_{it}$ | $−0.576^{+}$ | −0.056 | $−0.247^{+}$ | −0.204 | $−0.034^{+}$ | −0.023 |
| | (0.332) | (0.387) | (0.132) | (0.152) | (0.019) | (0.022) |
| $Adoption_{it}$ | 0.392 | 2.234 | $2.842^{**}$ | $3.503^{***}$ | $0.352^{*}$ | $0.391^{*}$ |
| | (1.712) | (1.755) | (0.918) | (1.021) | (0.157) | (0.178) |
| $\log(MeanTenure_{it})$ | $0.290^{***}$ | $0.281^{***}$ | $0.151^{***}$ | $0.161^{**}$ | $0.026^{***}$ | $0.025^{***}$ |
| | (0.065) | (0.075) | (0.041) | (0.056) | (0.006) | (0.005) |
| $\log(HeadCount_{it})$ | $1.064^{***}$ | $1.018^{***}$ | $0.245^{**}$ | $0.204^{*}$ | $−0.193^{***}$ | $−0.196^{***}$ |
| | (0.187) | (0.194) | (0.079) | (0.084) | (0.015) | (0.017) |
| No. of observations | 35,564 | 33,626 | 35,564 | 33,626 | 35,564 | 33,626 |
| No. of teams | 2,092 | 1,978 | 2,092 | 1,978 | 2,092 | 1,978 |
| Team and year-month FE | Yes | Yes | Yes | Yes | Yes | Yes |

**Online Appendix Table OA9. Estimated Effects of AI Adoption on Output by Hierarchical Relationship and Nearest Senior Member**

This table examines whether the senior-junior estimates in Table 6 hold when the gap to the nearest senior member is added. $NearestSeniorGap_i$ averages, over team $i$'s junior members, each member's time-zone gap to the nearest senior member and is zero for teams without junior members. $Adoption_{it} \times \log(NearestSeniorGap_i)$ enters jointly with the interactions in Equation (4). As in Table 6, the table shows the distance interactions in Equation (4). Columns, samples, weights, controls, fixed effects, and standard errors follow Table 6. $Log(x)=\ln(1+x)$. + $p<0.10$, * $p<0.05$, ** $p<0.01$, *** $p<0.001$.

| DV | $\log(Release_{it})$ | | $\log(Contribution_{it})$ | |
|---|---|---|---|---|
| Sample | Full | CEM | Full | CEM |
| | (1) | (2) | (3) | (4) |
| $Adoption_{it} \times \log(SeniorJuniorGap_i)$ | $0.254^{*}$ | $0.240^{*}$ | $0.214^{***}$ | $0.246^{***}$ |
| | (0.109) | (0.111) | (0.058) | (0.060) |
| $Adoption_{it} \times \log(JuniorJuniorGap_i)$ | −0.115 | −0.142 | 0.078 | 0.072 |
| | (0.109) | (0.111) | (0.057) | (0.059) |
| $Adoption_{it} \times \log(SeniorJuniorDistance_i)$ | $-0.073^{**}$ | $-0.078^{**}$ | $-0.022^{+}$ | $-0.024^{+}$ |
| | (0.024) | (0.025) | (0.013) | (0.013) |
| $Adoption_{it} \times \log(JuniorJuniorDistance_i)$ | $0.052^{*}$ | $0.053^{*}$ | 0.008 | 0.009 |
| | (0.021) | (0.022) | (0.011) | (0.011) |
| $Adoption_{it} \times \log(NearestSeniorGap_i)$ | 0.032 | 0.073 | −0.005 | −0.010 |
| | (0.093) | (0.096) | (0.050) | (0.052) |
| $Adoption_{it} \times \log(Offices_i)$ | 0.215 | 0.254 | $-0.569^{***}$ | $-0.609^{***}$ |
| | (0.167) | (0.174) | (0.088) | (0.091) |
| $Adoption_{it}$ | −0.140 | −0.151 | $1.269^{***}$ | $1.276^{***}$ |
| | (0.142) | (0.146) | (0.077) | (0.080) |
| $\log(MeanTenure_{it})$ | $0.217^{***}$ | $0.182^{***}$ | $0.184^{***}$ | $0.172^{***}$ |
| | (0.028) | (0.029) | (0.019) | (0.023) |
| $\log(HeadCount_{it})$ | $1.128^{***}$ | $1.145^{***}$ | $0.240^{***}$ | $0.215^{***}$ |
| | (0.105) | (0.108) | (0.038) | (0.044) |
| No. of teams | 7,074 | 6,816 | 7,074 | 6,816 |
| No. of observations | 120,258 | 115,872 | 120,258 | 115,872 |
| Team and year-month FE | Yes | Yes | Yes | Yes |

**Online Appendix Table OA10. Associations of Broader AI Use With Team Output**

This table examines associations of broader AI use with $\log(Release_{it})$ and $\log(Contribution_{it})$ by distance to senior members. $AIUsers_{it}$ counts developers in team $i$ with at least one AI coding assistant interaction in month $t$. Its logged value replaces the initial-adoption indicator. It measures the breadth of use rather than each developer’s frequency of use. Its interactions with the logged average gap and physical distance to senior members and with office count enter jointly. Samples, weights, log(x), controls, fixed effects, and standard errors follow Table 4. * $p<0.05$, ** $p<0.01$, *** $p<0.001$.

| DV | $\log(Release_{it})$ | | $\log(Contribution_{it})$ | |
|---|---|---|---|---|
| Sample | Full | CEM | Full | CEM |
| | (1) | (2) | (3) | (4) |
| $\log(AIUsers_{it}) \times \log(GapToSeniors_i)$ | $0.151^{**}$ | $0.154^{**}$ | $0.251^{***}$ | $0.266^{***}$ |
| | (0.054) | (0.055) | (0.027) | (0.028) |
| $\log(AIUsers_{it}) \times \log(DistanceToSeniors_i)$ | −0.023 | −0.024 | $-0.021^{**}$ | $-0.020^{*}$ |
| | (0.016) | (0.016) | (0.008) | (0.008) |
| $\log(AIUsers_{it}) \times \log(Offices_i)$ | 0.169 | 0.171 | $-0.397^{***}$ | $-0.431^{***}$ |
| | (0.126) | (0.130) | (0.061) | (0.063) |
| $\log(AIUsers_{it})$ | −0.039 | −0.039 | $0.967^{***}$ | $0.971^{***}$ |
| | (0.103) | (0.106) | (0.053) | (0.055) |
| $\log(MeanTenure_{it})$ | $0.223^{***}$ | $0.189^{***}$ | $0.192^{***}$ | $0.180^{***}$ |
| | (0.028) | (0.029) | (0.018) | (0.023) |
| $\log(HeadCount_{it})$ | $1.113^{***}$ | $1.132^{***}$ | $0.196^{***}$ | $0.168^{***}$ |
| | (0.105) | (0.109) | (0.038) | (0.043) |
| No. of teams | 7,074 | 6,816 | 7,074 | 6,816 |
| No. of observations | 120,258 | 115,872 | 120,258 | 115,872 |
| Adjusted $R^2$ | 0.633 | 0.654 | 0.794 | 0.787 |
| Team and year-month FE | Yes | Yes | Yes | Yes |